\documentclass[aps,prd,reprint,longbibliography, nofootinbib,superscriptaddress,floatfix]{revtex4-2}

\usepackage{slashed}
\usepackage{verbatim}
\usepackage[T1]{fontenc}
\usepackage{mathbbol}
\usepackage[dvipsnames]{xcolor}
\usepackage{orcidlink}
\usepackage[english]{babel}
\usepackage{lipsum}
\usepackage{physics}
\usepackage{dcolumn}
\usepackage{tensor}
\usepackage{comment}
\usepackage{graphicx,color,overpic,mathtools}
\usepackage{amsthm,amsmath,amssymb,mathrsfs}
\usepackage{braket,bm,bbm,setspace}
\usepackage{cancel}
\usepackage{float}
\usepackage{xargs}
\definecolor{myred}{RGB}{179, 27, 27}
\definecolor{teal}{RGB}{0, 128, 128}
\definecolor{myblue}{RGB}{71, 81, 200}
\usepackage{hyperref}
\hypersetup{
	colorlinks=true,
	linkcolor=teal, 
	citecolor=teal, 
	urlcolor=teal  
}
\usepackage{fontawesome}

\begin{document}
\title{Ringdown of rotating black holes in dark matter halos: Spin dependence and redshift}
\author{Kyriakos Destounis}
\affiliation{CENTRA, Departamento de Física, Instituto Superior Técnico – IST, Universidade de Lisboa – UL, Avenida Rovisco Pais 1, 1049-001 Lisboa, Portugal}
\affiliation{School of Applied Mathematical and Physical Sciences – SEMFE, Physics Department, National Technical University of Athens -- Polytechnic Campus, Zografou 15772, Athens, Greece}
\author{Pedro G. S. Fernandes}
\affiliation{CENTRA, Departamento de Física, Instituto Superior Técnico – IST, Universidade de Lisboa – UL, Avenida Rovisco Pais 1, 1049-001 Lisboa, Portugal}
\begin{abstract}
A matter halo shifts the oscillation frequencies and damping rates of a rotating black hole. A central question in black-hole spectroscopy is how much of this shift can be predicted from the vacuum Kerr spectrum. We compute the fundamental mode and first two massless scalar overtones connected to the Kerr $\ell=m=2$ modes for black holes in Hernquist-like and smoothly truncated Navarro--Frenk--White (NFW) halos. For each profile, we sample eight spins, two halo mass ratios, and two compactness values. At matched horizon mass and spin, both profiles lower the oscillation frequencies. At $\chi=0.9$ and $\mathcal C=10^{-1}$, the reductions are $29$-$31\%$ for Hernquist-like halos and $19$-$20\%$ for NFW. Both halos weaken damping at low spin and can strengthen it at high spin. At fixed spin, we vary the compactness from $10^{-6}$ to $10^{-1}$ and find that the complex frequency shift is proportional to the halo's central potential in the dilute limit. A one-parameter Kerr fit reproduces the complex shifts to within $4\%$ across the compact-halo spin scans. Matching the horizon area and angular momentum to Kerr gives shift errors below $0.6\%$ across the spin scans. At high spin, the halo can make a mode oscillate more slowly and decay faster because the redshift also changes the spin of its local Kerr description.
\end{abstract}

\maketitle

%%%%%%%%%%%%%%%%%%%%%%
\section{Introduction}

After a binary black hole (BH) merger, the remnant settles toward equilibrium and emits a gravitational-wave (GW) ringdown. Its linear response is characterized by quasinormal modes (QNMs), whose complex frequencies set the oscillation frequencies and damping times \cite{Leaver:1985ax,Berti:2009kk,Destounis:2023ruj,Berti:2025hly}. For a vacuum Kerr BH, the mass and spin fully determine the spectrum. If several modes can be measured, each must be consistent with the same remnant parameters. This is the basis of BH spectroscopy \cite{Dreyer:2003bv,Berti:2005ys}. Overtones can contribute substantially to the early ringdown, and the analysis of GW250114 tested Kerr consistency using the fundamental quadrupolar mode and its first overtone \cite{Giesler:2019uxc,LIGOScientific:2025wao}.

The vacuum spectrum provides a reference for determining what surrounding matter does to the signal. Accretion flows, stellar distributions, and dark matter can change the background gravitational field. They can also affect a binary through accretion or drag, and the matter itself can respond to a perturbation \cite{Barausse:2014tra,Cardoso:2021wlq,Cardoso:2022whc}. In ringdown, the frequencies and the excitation of the modes both matter. Model changes to the wave potential can shift the complex spectrum appreciably, even when real-frequency scattering observables or the early waveform change little \cite{Jaramillo:2020tuu,Cheung:2021bol,Rosato:2024arw,Spieksma:2024voy}. A nearly common redshift of the modes can also be absorbed into the inferred mass. Predicting the pole shifts is therefore one step toward assessing the environmental imprint on a measured GW signal.

Galactic dark matter halos provide a setting in which to study the effect of a distributed source on the BH geometry. The Hernquist profile gives an analytic model of a centrally concentrated system, while the Navarro--Frenk--White (NFW) profile describes halos in cosmological simulations \cite{Hernquist:1990be,Navarro:1996gj}. At the same halo mass and scale radius, a Hernquist profile and a truncated NFW profile generally give different central potentials. Relativistic spherical halo models incorporate the matter as a source of the Einstein equations, including models with anisotropic stresses associated with orbiting matter \cite{Cardoso:2021wlq,Konoplya:2022hbl,Fernandes:2025lon}. Such models have been used to study lensing and the effects of halos on orbital precession and GW emission \cite{Kouniatalis:2025itj,Destounis:2022obl,Cardoso:2022whc}. Dark matter can also form a central spike. Relativistic treatments of spikes around spherical and rotating BHs show how the near-BH density distribution enters inspiral predictions \cite{Speeney:2022ryg,Mitra:2025tag}. See e.g. Refs.~\cite{Jusufi:2022jxu,Figueiredo:2023gas,Speeney:2024mas,Shen:2023erj,Shen:2024qbb,Maeda:2024tsg,Macedo:2024qky,Xavier:2023exm,Dai:2023cft,Konoplya:2021ube,Ovgun:2025bol,Myung:2024tkz,Gliorio:2025cbh,Joshi:2011zm} for other works on black holes embedded in dark matter halos.

The spherical QNM results establish a baseline for the rotating problem. In a dilute Hernquist-like halo, the dominant shift comes from the gravitational redshift between the region near the BH and infinity. The central potential controls this redshift, so the shift is linear in halo compactness at fixed profile to leading order \cite{Cardoso:2021wlq,Pezzella:2024tkf,Destounis:2026mft}. The density profile affects the axial spectrum even at fixed compactness \cite{Bhowmik:2026owi}. Test-field studies probe how the geometry affects scalar QNMs and scattering \cite{Lutfuoglu:2025kqp,Mollicone:2024lxy}. Gravitational perturbations can also excite the halo. Calculations in spherical halos find parity-dependent QNM shifts beyond a common redshift and additional contributions from fluid modes \cite{Destounis:2026mft,Liang:2026uut}. Nonzero radial pressure can further change how the oscillation and damping shifts depend on compactness \cite{Fu:2026upf}.

Rotation changes both the background geometry and the vacuum spectrum against which the shifts are measured. Rotating halo metrics based on prescribed dark matter profiles have been used to study QNMs and superradiance \cite{Xu:2018wow,Liu:2022ygf,Wang:2026dte}. Solving the stationary, axisymmetric Einstein equations with an anisotropic fluid yields rotating BHs in matter halos whose circular orbits and images can deviate more strongly from Kerr as spin increases \cite{Fernandes:2025osu}. Studies of bound orbits find resonant islands when a fluid halo or a scalar cloud breaks the integrability of Kerr geodesics \cite{Destounis:2025tjn,Xu:2026qrg}. Spectral methods have also made it possible to construct rotating geometries and compute their scalar QNMs when the radial and angular equations do not separate \cite{Fernandes:2022gde,vanderSteen:2026qva}.

Here we construct and use rotating equilibrium geometries to compare Hernquist-like and smoothly truncated NFW halos. We follow the fundamental mode and first two overtones that reduce to the Kerr $\ell=m=2$ modes. A massless test scalar field isolates the effect of the equilibrium geometry on wave propagation. We compare each QNM with Kerr at the same horizon mass and spin. The fixed-spin sequences test how the shift scales with compactness, and the spin scans test how the frequency shifts vary with BH spin at fixed halo mass ratio and compactness. The local time rescaling affects both the frequency measured at infinity and the horizon mass used to define the spin. This motivates evaluating the vacuum modes at an effective Kerr spin in addition to rescaling the frequency. We test this relation with a compactness fit and with a separate estimate from the horizon area and angular momentum. Both halo profiles lower the oscillation frequencies relative to Kerr, while the spin dependence can reverse the sign of the damping shift. We use geometrized units with $G=c=1$.

\section{Halo backgrounds and scalar perturbations}
\label{sec:background}

\subsection{Common geometry}

We consider a stationary, axisymmetric, circular metric in quasi-isotropic coordinates given by
\begin{align}
 ds^2 &= -A\,dt^2+B\left(dr^2+r^2d\theta^2\right)
     +C(d\phi-\tilde{\omega}\,dt)^2, \label{eq:metric}\\
 A &= f\,\frac{N_-^2}{N_+^2}, \qquad B=\frac{gh}{f}N_+^4,\nonumber\\
 C &= \frac{g}{f}N_+^4r^2\sin^2\theta,\qquad
 N_\pm=1\pm\frac{r_H}{r}.\nonumber
\end{align}
The metric functions $f,g,h,\tilde{\omega}$ depend on $r,\theta$, and where $r=r_H$ is the coordinate radius of the event horizon. Both halos are modeled as an anisotropic fluid with vanishing radial pressure $p_r=0$ and angular velocity $\Omega=\tilde{\omega}$. With this choice, the total angular momentum $J$ equals the horizon angular momentum. The reader is referred to Ref.~\cite{Fernandes:2025osu} for details on the physical setup. The masses used for the comparison are
\begin{equation}
 M_{\rm BH}=\frac{\kappa A_H}{4\pi}+2\Omega_H J,
 \qquad M_{\rm halo}=M_{\rm ADM}-M_{\rm BH},
 \label{eq:masses}
\end{equation}
where $A_H$, $\kappa$, and $\Omega_H$ are the horizon area, surface gravity, and angular velocity, respectively.

\subsection{Hernquist-like and truncated NFW profiles}

For the Hernquist-like halo we use the matter source of Ref.~\cite{Fernandes:2025osu}, whose energy density is
\begin{equation}
 \epsilon(r)=
 \frac{\mathcal{M}(a_0+r_H)}{2\pi r(r+a_0)^3 b(r)^5}
 \left(1-\frac{r_H}{r}\right)^2,
 \label{eq:density}
\end{equation}
where $a_0$ is the halo scale, $\mathcal{M}$ is the halo mass parameter of the equilibrium solver, and $b(r)$ is given in Ref.~\cite{Fernandes:2025osu}.

For the NFW halo we use the reference density of Ref.~\cite{Navarro:1996gj} with the smooth outer truncation of Ref.~\cite{Baltz:2007vq},
\begin{equation}
 \rho_\tau(r)=
 \frac{\rho_s}{u(1+u)^2(1+u^2/\tau^2)},\qquad
 u=\frac{r}{r_s},\quad \tau=\frac{r_t}{r_s},
 \label{eq:nfw-density}
\end{equation}
where $\rho_s$ is the density normalization, $r_s$ is the scale radius, and $r_t$ is the truncation radius. The $r^{-5}$ tail gives a finite total mass. We set $\tau=10$ in the main scans and vary it separately to test the sensitivity to the outer halo.

To specify the NFW source in quasi-isotropic coordinates, define $r_0=rN_+^2$ and $q(r)=\rho_\tau(r_0)N_+^3N_-^2$. The energy density is $\epsilon=q/b_{\rm NFW}^5$, where the static conformal factor $b_{\rm NFW}$ solves
\begin{equation}
 \begin{aligned}
 (r^2 b_{\rm NFW}')'&=-2\pi r^2q,\\
 b_{\rm NFW}(\infty)&=1,\qquad
 b_{\rm NFW}'(r_H)=-\frac{b_{\rm NFW}(r_H)}{2r_H}.
 \end{aligned}
 \label{eq:nfw-conformal}
\end{equation}
The $N_-^2$ factor in both sources makes the density vanish quadratically at the horizon. The prescribed NFW fluid violates the dominant energy condition near the horizon, as in Ref.~\cite{Fernandes:2025osu}. We define the compactness as $\mathcal C=M_{\rm halo}/a_0$ for the Hernquist-like profile and $\mathcal C=M_{\rm halo}/r_s$ for NFW. The comparison uses the same mass ratios $M_{\rm halo}/M_{\rm BH}$ and numerical values of $\mathcal C$ for both profiles. The profile dependence of the central potential enters the redshift model in Sec.~\ref{sec:dilute}.

\subsection{Scalar perturbations}

A scalar field perturbation obeys the Klein-Gordon equation, i.e., $\Box_g\Phi=0$. Stationarity and axial symmetry allow the decomposition $\Phi=e^{-i\omega_n t+im\phi}\psi(r,\theta)$, where $\omega_n$ is the complex QNM frequency, where $n$ denotes the overtone number, such that $n=0$ is the fundamental mode that decays last in a ringdown signal. 

Writing $\mathcal D=\sqrt{-\det(g_{\mu\nu})}=Br\sqrt{AC}$, the equation for $\psi$ becomes
\begin{align}
 &\frac{1}{\mathcal D}\partial_r
     \left(\frac{\mathcal D}{B}\partial_r\psi\right)
 +\frac{1}{\mathcal D}\partial_\theta
     \left(\frac{\mathcal D}{Br^2}\partial_\theta\psi\right)
 \nonumber\\
 &\quad+\left[\frac{(\omega_n-m\tilde{\omega})^2}{A}-\frac{m^2}{C}\right]\psi
 =0. \label{eq:scalar}
\end{align}
At fixed azimuthal number $m$, this equation depends on both $r$ and $\theta$. We study modes that are even under reflection across the equatorial plane and reduce to $\ell=m=2$ modes in Kerr.

Using the compactified coordinate $x=1-2r_H/r$, the QNM boundary conditions give the leading radial dependence
\begin{align}
 \psi &\sim (1+x)^{-i(\omega_n-m\Omega_H)/\kappa}
     &&(x\to-1), \label{eq:ingoing}\\
 \psi &\sim \frac{e^{i\omega_n r_*}}{r}
     &&(x\to 1), \label{eq:outgoing}
\end{align}
Here, $r_*$ is the radial tortoise coordinate, with $r_* = r+2M_{\rm ADM}\ln(r/L)+O(1)$ at infinity, where $L$ is an arbitrary length scale. The horizon exponent follows from $\sqrt{B/A}\sim[\kappa(r-r_H)]^{-1}$ in the quasi-isotropic radius. Regularity on the axis requires $\psi\propto(\sin\theta)^{|m|}$ there.

\section{Numerical setup and validation}
\label{sec:numerical}

\subsection{Equilibrium configurations and mode calculation}

We solve the equilibrium equations of Ref.~\cite{Fernandes:2025osu} using spectral methods based on Chebyshev and cosine collocation~\cite{Fernandes:2022gde}. Two independent implementations of the numerical solver, in Julia and Python, were developed and cross-validated, yielding excellent agreement between their results.

For the Hernquist-like configurations, a stretched compact radial coordinate resolves the near-horizon region and the transition at $r\sim a_0$. For the NFW configurations, multiple radial domains resolve the near-horizon region and the outer halo. We tune the density normalization and halo scale for each of the four combinations of $M_{\rm halo}/M_{\rm BH}=10,10^3$ and $\mathcal C=10^{-1},10^{-3}$. For each profile, the scale in units of $M_{\rm BH}$ is $(M_{\rm halo}/M_{\rm BH})/\mathcal C$, with scale radius $a_0$ for the Hernquist-like halo and $r_s$ for NFW. We construct non-vacuum rotating spacetimes with the following varying dimensionless spins $\chi=J/M_{\rm BH}^2$:
\begin{align}
 \chi\in\{&0.010,0.206,0.402,0.598,\nonumber\\
 &0.794,0.830,0.865,0.9\}.
 \label{eq:spins}
\end{align}
We normalize all frequencies as $\widehat{\omega}_n=M_{\rm BH}\omega_n$ with respect to time normalized at infinity. The horizon Smarr mass in Eq.~\eqref{eq:masses} sets the scale. In the 32 Hernquist-like spin-scan equilibrium configurations, the relative pole-to-equator variation in $\kappa$ is below $2.8\times10^{-7}$ and the relative ADM--Komar mass discrepancy is below $4.6\times10^{-7}$. We also check finite-radius Komar angular momentum and refine the highest-spin equilibrium separately. Table~\ref{tab:equilibrium-catalogue} lists the Hernquist-like backgrounds used in the scans and validation. In the NFW checks we vary the domain interfaces and the radial and polar resolutions. Table~\ref{tab:nfw-equilibrium-catalogue} lists the NFW configurations used in the scans and validation. The largest sampled off-grid residual $r^2|G_{\hat a\hat b}-8\pi T_{\hat a\hat b}|$ on the refined NFW equilibrium configurations is $4.1\times10^{-11}$.

We factor out the axis behavior and the radial factors in Eqs.~\eqref{eq:ingoing}--\eqref{eq:outgoing} and use collocation in radius and polar angle to solve for the regular amplitude. This gives a quadratic eigenvalue problem in ${\omega}_n$. We independently integrate the horizon Frobenius solution and match it to an outgoing solution on a rotated exterior radial contour. Rotation of the contour allows the outgoing wave to decay for the frequencies of interest. On finite contours we impose the outgoing condition at the outer end and vary its position to check sensitivity to the truncation. We select the branches associated with the Kerr $\ell=m=2$ poles and use $n=0,1,2$ for the fundamental and the first two overtones. At high spin and for widely separated radial scales, we also fit the difference between the numerical metric and a local Kerr reference. We continue the fit into the complex plane and restore the Kerr contribution when evaluating the wave operator. We assess stability by changing wave and equilibrium resolution, fit representation, and radial contour as appropriate to each case. Appendix~\ref{app:convergence} collects the Hernquist-like convergence checks, and Appendix~\ref{app:exterior} tests outgoing propagation through the full Hernquist-like halo.

For the NFW modes, the scalar matching checks vary the background grid, angular resolution, and outgoing contour. The largest spread in the complex frequency is $1.6\times10^{-5}$, and the spread is at most $1.2\times10^{-12}$ at $\mathcal C=10^{-6}$. In ten checks, extending the rotated outgoing ray to length $1.6r_t$ changes the poles by at most $1.2\times10^{-13}$. Even in the most dilute NFW halo, the frequency shift from Kerr is of order $10^{-6}$, roughly six orders of magnitude larger than the largest numerical spread at that compactness. With the shifts from Kerr resolved in both halo profiles, we can test whether a common redshift model accounts for the changes in oscillation frequency and damping.

\subsection{Spherical and Kerr benchmarks}

For the exact solution describing a spherical BH in a Hernquist-like halo \cite{Cardoso:2021wlq}, we write $g_{tt}=-F(r)$ and $g^{rr}=G(r)$ in areal radius $r$. The separated wave function $u=r\psi_\ell$ obeys
\begin{align}
 \frac{d^2u}{dr_*^2}&+\bigl[\omega_n^2-V_\ell(r)\bigr]u=0,\qquad
 \frac{dr_*}{dr}=\frac{1}{\sqrt{F(r)G(r)}},\nonumber\\
 V_\ell(r)&=F(r)\frac{\ell(\ell+1)}{r^2}+\frac{[F(r)G(r)]'}{2r},
 \label{eq:spherical}
\end{align}
where the prime denotes $d/dr$. We solve this equation by areal-radius shooting and compare with angularly resolved matching on the same metric in quasi-isotropic coordinates. We benchmark the $\ell=2$ modes at input halo mass $10M_{\rm geom}$ and scale $100M_{\rm geom}$, where $M_{\rm geom}=r_H/2$ is the central mass parameter of the exact solution. The two methods differ in $M_{\rm geom}\omega_n$ by magnitudes of $1.97\times10^{-12}$, $1.57\times10^{-10}$, and $7.29\times10^{-9}$ for $n=0,1,2$, respectively. For the second overtone, the frequency error of radial collocation on one fixed contour stayed near $2.3\times10^{-5}$, even when the residual of the discretized wave equation was of order $10^{-12}$.

The static limit of the rotating Hernquist-like model has a different density law and metric \cite{Fernandes:2025osu}. We check that equilibrium using the analytic conformal factor from the same reference and an independent radial quadrature for the lapse with $p_r=0$. At the finest resolution of $30\times4$ per radial domain, the two calculations agree within $1.9\times10^{-11}$ in the dimensionless metric functions sampled in the four spherical equilibrium tests. To compare the two spectra, we convert the central mass of the exact spherical solution to the horizon mass $M_{\rm BH}=M_{\rm geom}e^{\Upsilon(r_H)/2}$, where $\Upsilon$ is the halo contribution to $\log(-g_{tt})$ in that solution \cite{Cardoso:2021wlq}. At matched $(M_{\rm halo}/M_{\rm BH},a_0/M_{\rm BH})=(10,100)$, the static limit of the rotating model gives oscillation frequencies about $1.1\%$ higher and damping rates about $1.2\%$ higher than the exact spherical solution. The frequencies at $\chi=0.002,0.005,0.010$ approach those of the static limit as spin decreases. The fundamental frequency changes from $0.401827-0.080024i$ at $\chi=0.010$ to $0.400789-0.080025i$ in the static limit.

In vacuum, we compare a continued-fraction calculation \cite{Leaver:1985ax,Cook:2014cta} with a separate integration of the radial Kerr equation. The two radial methods use the same spheroidal angular eigenvalue calculation. They agree within $8.3\times10^{-14}$ in $\widehat{\omega}_n$ over all 24 reference QNMs. As an additional equilibrium check outside the scan grid, we reconstruct the convergence test of Ref.~\cite{Fernandes:2025osu} with $\chi\simeq0.635$, $M_{\rm halo}/M_{\rm BH}\simeq10$, and $a_0/M_{\rm BH}\simeq100$. Its horizon and circular-orbit shifts agree within $0.15$ percentage points with the values in Table~I of the same reference. The fundamental and first overtone of this reconstruction are $0.489063-0.076619i$ and $0.47900-0.23211i$, respectively.

\section{Spin and halo dependence}
\label{sec:spin-results}

\begin{figure*}[t]
 \centering
 \includegraphics[width=\textwidth]{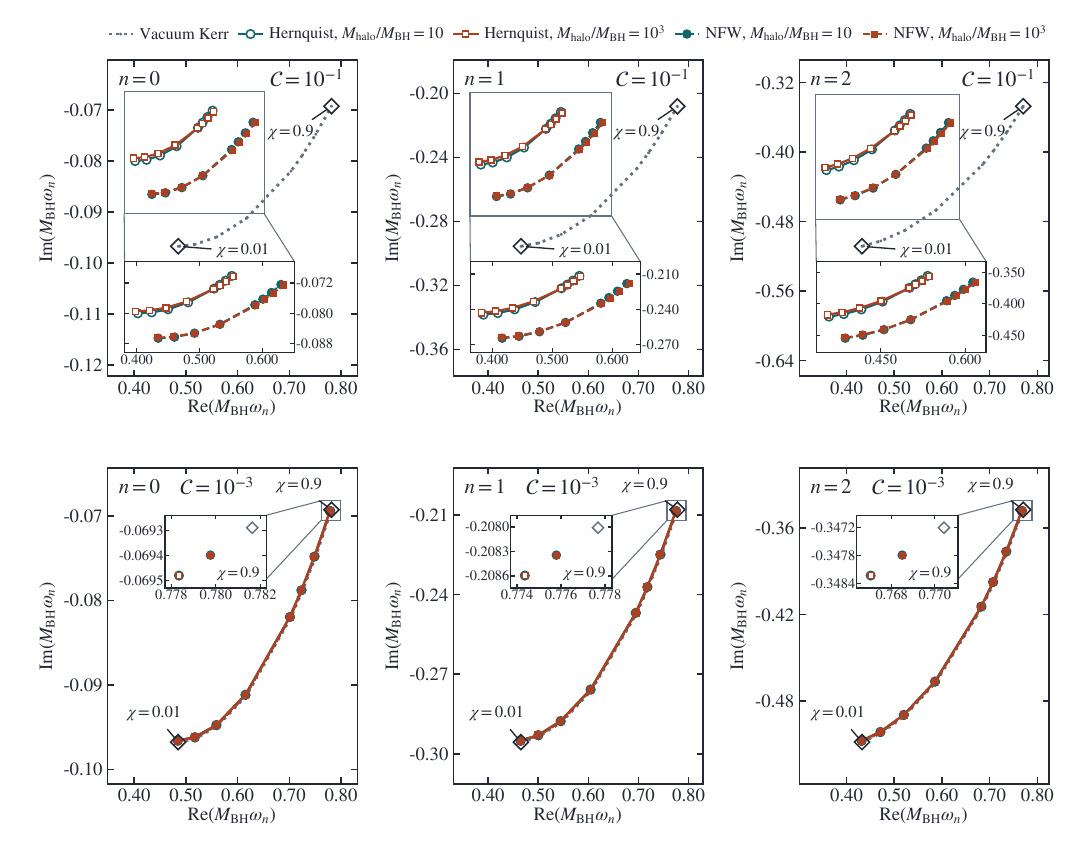}
 \caption{Scalar QNM trajectories in the complex plane for Hernquist-like and smoothly truncated NFW halos along the eight-spin sequences in Eq.~\eqref{eq:spins}. The columns give $n=0,1,2$, and the rows give $\mathcal C=10^{-1}$ and $10^{-3}$. We use $\mathcal C=M_{\rm halo}/a_0$ for the Hernquist-like profile and $\mathcal C=M_{\rm halo}/r_s$ for NFW, with $r_t=10r_s$. Solid lines with open markers show Hernquist-like halos, dashed lines with filled markers show NFW halos, and the dotted curve shows vacuum Kerr at matched horizon mass and spin. Circles and squares denote $M_{\rm halo}/M_{\rm BH}=10$ and $10^3$, respectively. The upper insets magnify the halo tracks. The lower insets show the frequencies at $\chi=0.9$, where the two mass ratios within each profile nearly coincide. Labels on the Kerr tracks give the lowest and highest spins.}
 \label{fig:trajectories}
\end{figure*}

\begin{figure*}[t]
 \centering
 \includegraphics[width=\textwidth]{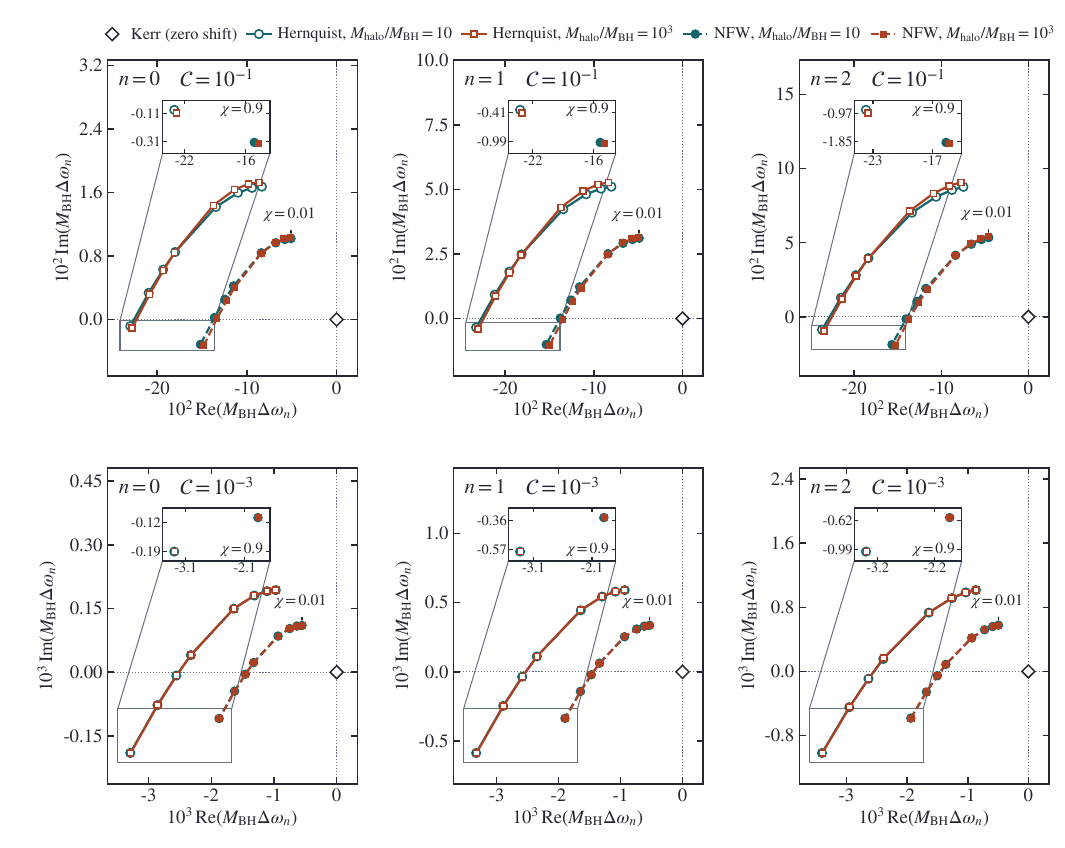}
 \caption{Complex frequency shifts $\Delta\widehat{\omega}_n=\widehat{\omega}_{n,\rm halo}-\widehat{\omega}_{n,\rm Kerr}$ for the Hernquist-like and truncated NFW sequences in Fig.~\ref{fig:trajectories}, at matched horizon mass and spin. The columns give $n=0,1,2$, and the upper and lower rows show $\mathcal C=10^{-1}$ and $10^{-3}$, respectively, with different axis scales. Solid lines with open markers show Hernquist-like halos, and dashed lines with filled markers show NFW halos. Circles and squares denote $M_{\rm halo}/M_{\rm BH}=10$ and $10^3$, respectively. Positive $\operatorname{Im}\Delta\widehat{\omega}_n$ denotes weaker damping than in Kerr. The diamond marks zero shift. The boxed regions locate the points at $\chi=0.9$ shown in the insets.}
 \label{fig:shifts}
\end{figure*}

Figures~\ref{fig:trajectories} and \ref{fig:shifts} show the complex frequencies and their displacements from Kerr for both profiles. The scans share the same halo mass ratios, numerical compactness values, and spin grid. For each profile, we compare the resulting QNMs with those of a Kerr reference. The oscillation frequencies lie below the corresponding Kerr values throughout both scans.

For $\mathcal C=10^{-1}$, the real part in the Hernquist-like halos is reduced by $17.2$--$17.9\%$ at $\chi=0.01$, $19.7$--$20.9\%$ at $\chi=0.402$, and $29.2$--$30.8\%$ at $\chi=0.9$, across the two masses and three modes. Over the same masses and modes, the NFW real frequencies are $10.5$--$10.7\%$ below Kerr at $\chi=0.01$ and $18.9$--$20.3\%$ below Kerr at $\chi=0.9$. In the Hernquist-like scan, changing the halo mass ratio from $10$ to $10^3$ at fixed compactness changes the real-frequency shift by less than one percentage point on the grid. At $\chi=0.9$, the real parts for the Hernquist-like $\mathcal C=10^{-3}$ halos are within $0.45\%$ of Kerr, thus dilute halos do not present significant departure from the Kerr QNMs.

The damping rate $\gamma=-\operatorname{Im}\widehat{\omega}_n$ for the Hernquist-like profile lies below Kerr at low and intermediate spin. The compact-halo damping correction changes sign between $\chi=0.865$ and $0.9$, where the three modes decay $1.2$--$2.8\%$ faster than Kerr. In the dilute halos the sign changes earlier, between $\chi=0.794$ and $0.83$. By $\chi=0.9$, their damping rates exceed Kerr by about $0.27$--$0.30\%$. The damping rates decrease along the sampled Hernquist-like sequences. Toward the high-spin end, the Kerr rates decrease more steeply.

In the dilute NFW halos, the damping shift changes sign between $\chi=0.794$ and $0.83$ for all three modes. In the compact NFW halos, the fundamental changes sign between $\chi=0.865$ and $0.9$, while the second overtone changes sign between $\chi=0.83$ and $0.865$.

Table~\ref{tab:two-spins} compares the complex frequencies and surface gravities for Kerr and both halo profiles at the two representative spins $\chi=0.402,0.9$. Appendix~\ref{app:exterior} compares the high-spin Hernquist-like shifts with the full-halo solutions and describes the second-overtone sensitivity to the complex continuation.

The two extra samples between $\chi=0.794$ and $0.9$ show how the Hernquist-like trajectories bend in the complex frequency plane. For the second overtone of the heavier dilute halo, the $\chi=0.865$ point lies about $2.1\times10^{-3}$ from the straight line joining the two ends in the complex frequency plane. This exceeds the numerical spread of the mode. The displacement is about $3.6\times10^{-4}$ for the corresponding compact halo. The lines in the figures connect the computed samples.

The compact Hernquist-like halos have $M_{\rm BH}\kappa\simeq0.165$ at $\chi=0.9$, compared with $0.152$ in Kerr. As spin increases, co-rotating Kerr modes can move toward their zero-damping limit \cite{Yang:2013uba}. The surface gravities in Table~\ref{tab:two-spins} show how a comparison at matched $\chi$ still allows different horizon scales. We examine the role of this difference in the dilute regime below.

\section{Halo redshift and the Kerr approximation}
\label{sec:dilute}

We fix the halo compactness, in order to assess how does the change in the scalar QNM spectrum depend on the BH spin. Figures~\ref{fig:trajectories} and \ref{fig:shifts} show two trends that a model must explain. The halo lowers the oscillation frequencies throughout the spin scans, and the fractional reduction grows toward high spin. The damping shifts change sign. At the same nominal compactness, the Hernquist-like halo produces a larger change in the oscillation frequency than the truncated NFW halo. We test whether these trends can be understood from the potential of the halo and the spin dependence of the vacuum Kerr spectrum.

For each mode we compare the dimensionless frequency $\widehat{\omega}_n$ with Kerr at the same $M_{\rm BH}$ and $\chi$. The shift is $\Delta\widehat{\omega}_n=\widehat{\omega}_{n,\rm halo}(\chi)-\widehat{\omega}_{n,\rm Kerr}(\chi)$. We first derive its leading spin dependence in the dilute limit and check its compactness scaling with a scan at fixed spin. We then construct two estimates for finite compactness and use the eight-spin sequences of Eq.~\eqref{eq:spins} to test how well each estimate follows the spin dependence of the complex shifts.

\begin{figure*}[t]
 \centering
 \includegraphics[width=\textwidth]{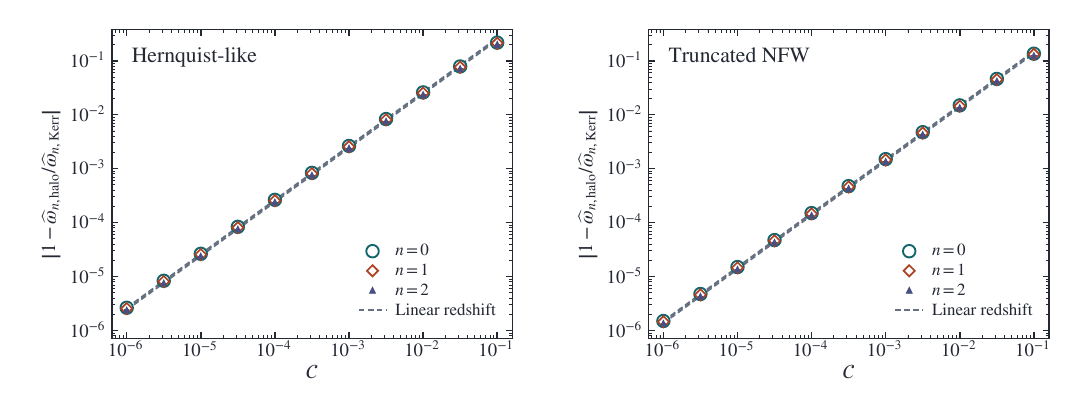}
 \caption{Fractional complex-frequency shift $\left|1-\widehat{\omega}_{n,\rm halo}/\widehat{\omega}_{n,\rm Kerr}\right|$ for the Hernquist-like (left) and smoothly truncated NFW (right) profiles at $M_{\rm halo}/M_{\rm BH}=10$ and $\chi=0.598$. The two panels use the same eleven nominal compactness values, with $\mathcal C=M_{\rm halo}/a_0$ for the Hernquist-like profile and $\mathcal C=M_{\rm halo}/r_s$ for NFW with $r_t=10r_s$. Different markers identify the fundamental mode and the first two overtones, $n=0,1,2$. The dashed lines show the leading redshift prediction in Eq.~\eqref{eq:redshift}, using the central potential of each profile. %Where visible, error bars show the numerical spread in the complex frequency divided by $\lvert\widehat{\omega}_{n,\rm Kerr}\rvert$.
 }
 \label{fig:dilute}
\end{figure*}

\subsection{Halo potential and the spherical limit}

The halo changes the rate of a clock near the BH relative to one at infinity. When the halo is dilute and its scale radius is large compared with the horizon, its contribution to the potential varies little across the region close to the BH. For a spherical reference density $\rho(r)$, the halo potential at the center, with zero potential at infinity, is $U_0=-4\pi\int_0^\infty \rho(r)\,r\,dr$. The total halo mass weights the same density by $4\pi r^2$. Thus the central potential can differ between profiles at the same mass and scale radius. We write
\begin{equation}
 U_0=-K\mathcal C,\qquad
 T=Zt,\qquad Z\simeq 1+U_0=1-K\mathcal C,
 \label{eq:halo-clock}
\end{equation}
where $t$ is normalized at infinity and $T$ is the time coordinate of the local vacuum approximation. A mode with local frequency $\omega_{\rm loc}$ has frequency $Z\omega_{\rm loc}$ in $t$. This factor applies to both the oscillation frequency and the damping rate.

The Newtonian Hernquist potential is $-M_{\rm halo}/(r+a_0)$, giving $K=1$ to leading order for the Hernquist-like source \cite{Hernquist:1990be,Cardoso:2021wlq,Pezzella:2024tkf}. For the truncated NFW reference density in Eq.~\eqref{eq:nfw-density}, taking the ratio of the potential and mass integrals gives $K=K_\tau$, with $\tau=r_t/r_s$ and
\begin{equation}
 K_\tau=
 \frac{\displaystyle\int_0^\infty
 \frac{du}{(1+u)^2(1+u^2/\tau^2)}}
 {\displaystyle\int_0^\infty
 \frac{u\,du}{(1+u)^2(1+u^2/\tau^2)}}.
 \label{eq:nfw-potential}
\end{equation}
For our choice $\tau=10$, $K_\tau\simeq0.569$. At the same numerical compactness, the truncated NFW halo therefore has a shallower central potential and a smaller leading redshift.

In the spherical limit the near-hole geometry is approximately Schwarzschild. At fixed geometric mass $M_{\rm geom}=R_H/2$, where $R_H$ is the areal horizon radius, the dimensional complex frequency is multiplied by $Z$. This gives the factor $1-\mathcal C$ for a diffuse Hernquist halo \cite{Cardoso:2021wlq,Pezzella:2024tkf}. In the exact spherical benchmark, the near-horizon lapse carries the factor $e^{\Upsilon(R_H)/2}$, which takes this form in the dilute limit. In our rotating comparison the mass is the horizon Smarr mass, which also depends on the time normalization. This distinction affects both the frequency normalization and the spin of the local Kerr reference.

\subsection{Spin dependence of the leading Kerr relation}

Approximate the geometry near the rotating BH by Kerr with mass $M_{\rm K}$ and angular momentum $J$, using the local time $T$. At leading order we neglect the residual metric deformation and any uniform angular shift. The surface gravity and horizon angular velocity measured in $t$ each acquire a factor of $Z$, while the horizon area and angular momentum are invariant under this change of time coordinate. Substituting these quantities in Eq.~\eqref{eq:masses} gives $M_{\rm BH}\simeq ZM_{\rm K}$. The local Kerr spin is then $\chi_{\rm K}=J/M_{\rm K}^2\simeq Z^2\chi$. For a given spin $\chi$ in the comparison with vacuum Kerr, this gives
\begin{equation}
 \widehat{\omega}_{n,\rm halo}(\chi)
 \simeq Z^2\widehat{\omega}_{n,\rm Kerr}(Z^2\chi).
 \label{eq:redshift-map}
\end{equation}
One factor of $Z$ converts the local frequency to the time at infinity and the other comes from the ratio $M_{\rm BH}/M_{\rm K}$. The same factor $Z^2$ in the spin argument shifts the point at which we evaluate the Kerr spectrum. In the limit $\mathcal C\to0$, both the prefactor and the spin argument return to their vacuum values. At zero spin the frequency at fixed horizon Smarr mass is scaled by $1-2K\mathcal C$ to leading order. The spherical factor $1-K\mathcal C$ above is recovered when the frequency is compared at fixed geometric mass.

Expanding Eq.~\eqref{eq:redshift-map} at fixed $\chi$ gives
\begin{align}
 \frac{\Delta\widehat{\omega}_n}{\mathcal C}
 \simeq -2K\bigl[\widehat{\omega}_{n,\rm Kerr}(\chi)+\chi\,\partial_\chi\widehat{\omega}_{n,\rm Kerr}(\chi)\bigr].
 \label{eq:redshift}
\end{align}
The first term in brackets gives the shift from rescaling the frequency at a given spin. The second gives the shift from moving along the Kerr spectrum to the lower local spin $\chi_{\rm K}$. Where the Kerr oscillation frequency increases with spin, both terms lower the real part. The fractional reduction depends on the logarithmic spin derivative of the Kerr oscillation frequency, multiplied by $\chi$. This accounts for a larger reduction at high spin even when the halo potential is held fixed.

For damping, define $\gamma_{\rm K}(\chi)=-\operatorname{Im}\widehat{\omega}_{n,\rm Kerr}(\chi)$ and $\Delta\gamma=-\operatorname{Im}\Delta\widehat{\omega}_n$. The same expansion gives
\[
 \Delta\gamma\simeq-2K\mathcal C
 \bigl[\gamma_{\rm K}(\chi)+\chi\,\partial_\chi\gamma_{\rm K}(\chi)\bigr].
\]
The direct rescaling weakens damping. Where the Kerr damping rate decreases with spin, evaluating it at the lower local spin strengthens damping. As the Kerr damping rate falls more steeply toward high spin, the second effect can dominate. For example, Table~\ref{tab:two-spins} shows weaker damping than Kerr at $\chi=0.402$ and stronger damping at $\chi=0.9$ for both halos.

The leading damping shift vanishes at the spins for which $\gamma_{\rm K}+\chi\,\partial_\chi\gamma_{\rm K}=0$. The halo profile enters as an overall factor at this order, so both profiles give the same predicted crossover for each mode. The three roots are $\chi\simeq0.824,0.822,0.817$ for $n=0,1,2$, respectively. All three lie within the numerical bracket between $\chi=0.794$ and $0.830$ for both profiles at $\mathcal C=10^{-3}$.

\begin{table*}[t]
 \caption{Scalar $\ell=m=2$ QNM frequencies and surface gravities for Kerr, Hernquist-like halos, and truncated NFW halos ($r_t=10r_s$) at $\chi=0.402$ and $0.9$. All entries at each spin use the same horizon mass.}
 \label{tab:two-spins}
 \small
 \setlength{\tabcolsep}{4pt}
 \begin{ruledtabular}
 \begin{tabular}{c l c c c c c c}
 $\chi$ & Background & $M_{\rm halo}/M_{\rm BH}$ & $\mathcal C$ & $M_{\rm BH}\kappa$ &
 $\widehat{\omega}_0$ & $\widehat{\omega}_1$ & $\widehat{\omega}_2$ \\
 \hline
 $0.402$ & Kerr & \textemdash & $0$ & $0.23899$ & $0.56013-0.09491i$ & $0.54592-0.28813i$ & $0.52128-0.49032i$ \\
  & Hernquist-like & $10$ & $10^{-1}$ & $0.20063$ & $0.45006-0.07895i$ & $0.43732-0.23998i$ & $0.41536-0.40932i$ \\
  & NFW & $10$ & $10^{-1}$ & $0.21585$ & $0.49215-0.08524i$ & $0.47881-0.25898i$ & $0.45575-0.44130i$ \\
  & Hernquist-like & $10^3$ & $10^{-1}$ & $0.19944$ & $0.44647-0.07854i$ & $0.43387-0.23872i$ & $0.41216-0.40710i$ \\
  & NFW & $10^3$ & $10^{-1}$ & $0.21565$ & $0.49141-0.08519i$ & $0.47810-0.25883i$ & $0.45512-0.44101i$ \\
  & Hernquist-like & $10$ & $10^{-3}$ & $0.23856$ & $0.55882-0.09473i$ & $0.54463-0.28758i$ & $0.52002-0.48940i$ \\
  & NFW & $10$ & $10^{-3}$ & $0.23875$ & $0.55939-0.09481i$ & $0.54518-0.28782i$ & $0.52056-0.48980i$ \\
  & Hernquist-like & $10^3$ & $10^{-3}$ & $0.23856$ & $0.55882-0.09473i$ & $0.54463-0.28758i$ & $0.52001-0.48940i$ \\
  & NFW & $10^3$ & $10^{-3}$ & $0.23875$ & $0.55939-0.09481i$ & $0.54518-0.28782i$ & $0.52056-0.48980i$ \\
 \hline
 $0.9$ & Kerr & \textemdash & $0$ & $0.15178$ & $0.78164-0.06929i$ & $0.77768-0.20801i$ & $0.77043-0.34720i$ \\
  & Hernquist-like & $10$ & $10^{-1}$ & $0.16499$ & $0.55157-0.07013i$ & $0.54512-0.21150i$ & $0.53341-0.35590i$ \\
  & NFW & $10$ & $10^{-1}$ & $0.16656$ & $0.62988-0.07242i$ & $0.62420-0.21808i$ & $0.61378-0.36593i$ \\
  & Hernquist-like & $10^3$ & $10^{-1}$ & $0.16526$ & $0.55363-0.07035i$ & $0.54723-0.21215i$ & $0.53561-0.35691i$ \\
  & NFW & $10^3$ & $10^{-1}$ & $0.16656$ & $0.63360-0.07253i$ & $0.62797-0.21838i$ & $0.61763-0.36638i$ \\
  & Hernquist-like & $10$ & $10^{-3}$ & $0.15237$ & $0.77835-0.06948i$ & $0.77435-0.20859i$ & $0.76703-0.34822i$ \\
  & NFW & $10$ & $10^{-3}$ & $0.15212$ & $0.77976-0.06940i$ & $0.77579-0.20834i$ & $0.76849-0.34779i$ \\
  & Hernquist-like & $10^3$ & $10^{-3}$ & $0.15237$ & $0.77835-0.06948i$ & $0.77436-0.20859i$ & $0.76703-0.34822i$ \\
  & NFW & $10^3$ & $10^{-3}$ & $0.15212$ & $0.77977-0.06940i$ & $0.77579-0.20834i$ & $0.76849-0.34779i$ \\
 \end{tabular}
 \end{ruledtabular}
\end{table*}

\subsection{Testing the dilute limit at fixed spin}

To isolate the compactness dependence, we hold $\chi=0.598$ and $M_{\rm halo}/M_{\rm BH}=10$ fixed and vary the halo scale $a_0$ or $r_s$. For each profile we sample eleven compactness values from $10^{-6}$ to $10^{-1}$, with consecutive values separated by a factor of $\sqrt{10}$. Figure~\ref{fig:dilute} shows the magnitude of the complex shift divided by the magnitude of the matched Kerr frequency. Equation~\eqref{eq:redshift} predicts a line of unit slope on these logarithmic axes. Both profiles approach their respective predictions as the halos become dilute. The damping sign is seen separately in the spin sequences of Fig.~\ref{fig:shifts}.

With centered spin differences of step $10^{-4}$ in the vacuum spectrum, Eq.~\eqref{eq:redshift} gives the Hernquist-like slopes $-1.6448+0.1494i$, $-1.6465+0.4454i$, and $-1.6464+0.7341i$ at $\chi=0.598$. The NFW slopes are the same expressions multiplied by $K_\tau$. The dependence on the truncation also appears in the numerical spectra at higher compactness. At $\chi=0.598$, $M_{\rm halo}/M_{\rm BH}=10$, and $\mathcal C=10^{-1}$, the real part of the fundamental is $0.50758$, $0.53272$, and $0.55040$ for $r_t/r_s=5,10,20$, respectively. The two approximations below are tested against the NFW sequences with $r_t=10r_s$.

Resolving the smallest Hernquist-like shifts requires controlling the error in the numerical poles. The fits of the metric differences in Sec.~\ref{sec:numerical} supply the halo metric on the complex radial contour, with the analytic Kerr contribution restored when evaluating the wave operator. We also use a local Kerr control to estimate the error from discretizing the scalar wave equation. With $D$ denoting the discrete radial and polar wave grid, the paired estimate of the halo pole is
\begin{equation}
 \widehat{\omega}_{n,\rm halo}^{D}
 -\widehat{\omega}_{n,\rm ctrl}^{D}
 +\widehat{\omega}_{n,\rm ctrl}^{\rm exact} .
 \label{eq:paired-bias}
\end{equation}
The two discrete terms use the same grid, so their difference can cancel common discretization errors. Adding back the continuum frequency of the control restores the absolute frequency. The local control is chosen for the numerical subtraction, and the physical shift is then measured from Kerr at the target mass and spin. Appendix~\ref{app:convergence} compares these estimates across equilibrium representations and outgoing contours. At $\mathcal C=10^{-6}$ we adopt the results of independent radial matching. The shift magnitudes for $n=0,1,2$ are $1.65\times10^{-6}$, $1.70\times10^{-6}$, and $1.80\times10^{-6}$, respectively. For the second overtone, the spread across the radial matching checks is $2.2\times10^{-8}$, about $1.3\%$ of the shift.

\subsection{Predicting the spin dependence at finite compactness}

Away from the dilute limit we ask whether the same Kerr relation can describe the complex shifts over the full spin scan. We retain the form of Eq.~\eqref{eq:redshift-map}, using a factor $\lambda$ in place of $Z^2$ to set both the frequency scale and the local spin at which the Kerr spectrum is evaluated. We estimate $\lambda$ first from halo compactness and then from horizon quantities. For each approximation we measure the residual as a fraction of the complex halo shift,
\begin{equation}
 e_\Delta=
 \frac{\lvert\widehat{\omega}_{n,\rm app}-\widehat{\omega}_{n,\rm halo}\rvert}
 {\lvert\widehat{\omega}_{n,\rm halo}-\widehat{\omega}_{n,\rm Kerr}(\chi)\rvert}.
 \label{eq:kerr-shift-error}
\end{equation}
where $\widehat{\omega}_{n,\rm app}$ is the predicted frequency. This normalization tests the accuracy of the change due to the halo even when that change is small compared with the full frequency. At $\chi=0.598$ and $M_{\rm halo}/M_{\rm BH}=10$, the linear prediction of Eq.~\eqref{eq:redshift} gives $e_\Delta<0.32\%$ for Hernquist-like halos and $e_\Delta<0.08\%$ for NFW through $\mathcal C=10^{-3}$. At $\mathcal C=10^{-1}$ the largest errors at this spin reach $22.1\%$ and $11.3\%$, respectively, motivating an estimate that retains the full Kerr dependence on the shifted spin.

\paragraph{Compactness fit.}
Using the depth of the central potential $q=K\mathcal C$, we take
\begin{align}
 q&=K\mathcal C,\qquad
 \lambda_{\rm fit}=1-\frac{2q}{1+b_{\rm fit}q},\nonumber\\
 \widehat{\omega}_{n,\rm fit}(\chi)
 &=\lambda_{\rm fit}\,
 \widehat{\omega}_{n,\rm Kerr}(\lambda_{\rm fit}\chi).
 \label{eq:kerr-compactness-fit}
\end{align}
This choice preserves the dilute result through $\lambda_{\rm fit}=1-2q+O(q^2)$ while allowing a correction at larger $q$. We determine one common coefficient $b_{\rm fit}$ for both profiles and all three modes by minimizing the mean of $e_\Delta^2$. The calibration uses six compactness values from $10^{-4}$ through $10^{-1.5}$ at $\chi=0.598$ and $M_{\rm halo}/M_{\rm BH}=10$, for 36 complex shifts in total. It gives $b_{\rm fit}=1.24035$. A spline through the vacuum continued-fraction results supplies $\widehat{\omega}_{n,\rm Kerr}$ at the shifted spins.

Calibrating at one spin fixes how the overall factor varies with compactness. At fixed compactness the predicted spin dependence then comes from the vacuum Kerr spectrum evaluated at $\lambda_{\rm fit}\chi$. Applying the same coefficient at $\mathcal C=10^{-1}$, beyond the calibration range, tests that relation across all eight spins and both mass ratios. The maximum errors in the complex shifts are $3.83\%$ for Hernquist-like halos and $2.78\%$ for NFW, and the errors relative to the full complex frequencies are below $0.80\%$. Table~\ref{tab:kerr-approx} gives the errors at both compactness values in the spin scans. These errors measure the accuracy of the complex shifts as a whole. The damping crossover is assessed by the sign of $\Delta\gamma$.

\paragraph{Horizon estimate.}
If the equilibrium solution is known, the horizon provides a separate way to infer the local Kerr mass and spin. The Kerr mass with the measured horizon area $A_H$ and angular momentum $J$ is
\begin{equation}
 M_{\rm K}^{(A,J)}=\sqrt{\frac{A_H}{16\pi}
                    +\frac{4\pi J^2}{A_H}} .
 \label{eq:kerr-area-mass}
\end{equation}
The corresponding spin is $J/(M_{\rm K}^{(A,J)})^2=\lambda_{A,J}\chi$, where $\lambda_{A,J}=(M_{\rm BH}/M_{\rm K}^{(A,J)})^2$. Using $\lambda_{A,J}$ in place of $\lambda_{\rm fit}$ in Eq.~\eqref{eq:kerr-compactness-fit} gives a prediction from the equilibrium horizon and the vacuum spectrum, with no coefficients calibrated to the halo frequencies. Because $A_H$ and $J$ are taken from each equilibrium, this estimate can account for changes in the rescaling along the spin sequence. It uses the same approximation to the local geometry as Eq.~\eqref{eq:redshift-map}.

Across the spin scans, the maximum errors relative to the complex shift are $0.56\%$ for Hernquist-like halos and $0.26\%$ for NFW. The corresponding maxima relative to the full complex frequencies are $0.11\%$ and $0.058\%$. The agreement with the horizon estimate shows how much of the spin dependence can be accounted for by evaluating the Kerr spectrum at the spin inferred from the equilibrium. For these scalar modes, the halo potential sets the scale of the shift in the dilute limit, while the variation of the Kerr spectrum with spin explains why the halo can lower the oscillation frequency and strengthen the damping at high spin.

\begin{table}[!ht]
 \caption{Maximum error in the complex halo shift, $100e_\Delta$, in percent for each spin scan. Each row includes 48 frequencies at eight spins, two halo mass ratios, and three modes. The $\mathcal C=10^{-1}$ rows test the compactness fit outside its calibration range. The columns compare the linear prediction, the compactness fit, and the horizon estimate.}
 \label{tab:kerr-approx}
 \begin{ruledtabular}
 \begin{tabular}{l c r r r}
 Profile & $\mathcal C$ & Linear & Fit & Horizon \\
 \hline
 Hernquist-like & $10^{-3}$ & $0.76$ & $0.59$ & $0.56$ \\
 Hernquist-like & $10^{-1}$ & $60.5$ & $3.83$ & $0.34$ \\
 NFW            & $10^{-3}$ & $0.45$ & $0.16$ & $0.028$ \\
 NFW            & $10^{-1}$ & $37.3$ & $2.78$ & $0.26$ \\
 \end{tabular}
 \end{ruledtabular}
\end{table}

\section{Conclusions}

The fundamental mode and both overtones oscillate more slowly than their matched Kerr counterparts throughout the Hernquist-like and truncated NFW spin scans. Compactness matters more than the change in halo mass at fixed compactness. At $\chi=0.9$ and $\mathcal C=10^{-1}$, the real frequencies are $29.2$--$30.8\%$ below Kerr in the Hernquist-like halos and $18.9$--$20.3\%$ below Kerr in the NFW halos. The damping shift also depends on spin. For $\mathcal C=10^{-3}$, all three modes in both profiles cross from weaker to stronger damping between $\chi=0.794$ and $0.830$.

The dilute limit connects these trends to the spherical redshift. The halo's central potential fixes the change in clock rate, with a smaller redshift for the truncated NFW profile at the same numerical compactness. When we compare rotating solutions at fixed horizon Smarr mass and spin, the same time rescaling also changes the spin of the Kerr geometry used to approximate the region near the horizon. The spin dependence of the Kerr damping rate then explains the sign change. Beyond the linear limit, one fitted coefficient in the compactness-based Kerr relation gives errors below $4\%$ of the complex shift across the compact spin scans. A Kerr comparison based on the horizon area and angular momentum gives errors below $0.6\%$ of the shift across the sampled spin sequences using only equilibrium quantities.

The computed modes describe a scalar field propagating on a fixed geometry. A gravitational ringdown calculation also requires a model for how the halo stress tensor responds to a metric perturbation. Extending the numerical calculation to other $(\ell,m)$ branches, halo profiles, and higher spins would test the range of the Kerr approximation. Solving the coupled metric and matter perturbations with a specified halo response would then allow a calculation of mode excitation and time-domain waveforms. Those waveforms could establish which environmental effects remain distinguishable after fitting the remnant mass and spin.

\section*{Data availability}

The authors can provide the equilibrium coefficients, frequency tables with convergence status, benchmark calculations, and Python scripts for reproducing the results and figures, upon reasonable request. The Julia code developed in Ref.~\cite{Fernandes:2025osu} to obtain equilibrium solutions is publicly available at \href{https://github.com/pgsfernandes/SpinningGalacticBlackHoles}{this repository \faGithub}.

\begin{acknowledgments}
K.D. acknowledges financial support provided by FCT–Fundação para a Ciência e a Tecnologia, I.P., under the Scientific Employment Stimulus – Individual Call – Grant No. 2023.07417.CEECIND/CP2830/CT0008. K.D. would also like to thank the Fundação para a Ciência e Tecnologia (FCT), Portugal, for the financial support to the Center for Astrophysics and Gravitation (CENTRA/IST/ULisboa) through grant No. UID/PRR/00099/2025 and grant No. UID/00099/2025.
P.~G.~S.~F.~is supported by national funds through FCT - Fundação para a Ciência e a Tecnologia, I.P., under the Scientific Employment Stimulus - Individual Call - contract 2024.11822.CEECIND.
This project has received funding from the European Union’s Horizon MSCA-2022 research and innovation programme “Einstein Waves” under grant agreement No. 101131233.
\end{acknowledgments}
%%%%%%%%%%%%%%%%%%%%%%%

\appendix

\section{Convergence and numerical cross-checks}
\label{app:convergence}

\subsection{Equilibrium and wave discretizations}

We assess the equilibrium and wave calculations separately. For the reconstruction at $\chi\simeq0.635$, Table~\ref{tab:geometry-refinement} shows the refinement of the horizon quantities and the two equilibrium consistency checks. The checks measure how nearly constant the surface gravity is on the horizon and how closely the ADM and Komar masses agree. The discretization of the wave equation and the representation of the exterior metric can both affect the computed frequencies.

\begin{table*}[!ht]
 \caption{Equilibrium refinement for a rotating BH in a Hernquist-like halo at $\chi\simeq0.635$, corresponding to Fig.~3 of Ref.~\cite{Fernandes:2025osu}. The last two columns give the magnitudes of the relative pole-to-equator surface-gravity difference and the relative ADM--Komar mass difference.}
 \label{tab:geometry-refinement}
 \begin{ruledtabular}
 \begin{tabular}{c r r r r}
 $N_x\times N_\theta$ & $M_{\rm BH}\kappa$ & $A_H/M_{\rm BH}^2$ &
 $\lvert\kappa_{\rm pole}/\kappa_{\rm eq}-1\rvert$ &
 $\lvert M_{\rm ADM}/M_{\rm Komar}-1\rvert$ \\
 \hline
 $112\times4$ & $0.1895664111$ & $56.46902741$ & $2.00\times10^{-7}$ & $4.03\times10^{-7}$ \\
 $144\times6$ & $0.1895663579$ & $56.46905233$ & $3.84\times10^{-9}$ & $7.69\times10^{-9}$ \\
 $168\times6$ & $0.1895663573$ & $56.46905248$ & $1.84\times10^{-10}$ & $4.20\times10^{-10}$ \\
 \end{tabular}
 \end{ruledtabular}
\end{table*}

We check the rotating wave calculation using the second overtones at the two sampled spins that bracket the damping crossover for the compact halos. At each parameter point, six collocation calculations use $200$--$224$ radial nodes and six polar nodes. They vary the fit degree from $26$ to $42$, the fit radius from $76M_{\rm BH}$ to $176M_{\rm BH}$, the outer contour parameter from $39M_{\rm BH}$ to $54M_{\rm BH}$, and the exterior angle from $1.13$ to $1.20$ radians. Four radial matching checks use polynomial and rational representations with four or six polar nodes. Table~\ref{tab:wave-checks} gives the largest frequency difference from the adopted pole within each group. The maximum discrete residual in these collocation checks is $7.2\times10^{-13}$, while the poles vary at the $10^{-6}$--$10^{-5}$ level. The checks at each point use the same equilibrium solution and share any errors in it. The frequency differences measure the combined sensitivity to the wave solver and to the continuation of the metric into the complex plane. Appendix~\ref{app:exterior} addresses the treatment of the far exterior.

\begin{table}[!ht]
 \caption{Wave cross-checks for $n=2$ at $\mathcal C=10^{-1}$. The last two columns give the maximum of $\lvert\widehat{\omega}_{n,\rm check}-\widehat{\omega}_{n,\rm adopted}\rvert$ among the six collocation runs and four radial matching runs, respectively.}
 \label{tab:wave-checks}
 \begin{ruledtabular}
 \begin{tabular}{r r c r r}
 $M_{\rm halo}/M_{\rm BH}$ & $\chi$ & $N_x\times N_\theta$ &
 Collocation & Radial matching \\
 \hline
 $10$   & $0.865$ & $88\times7$  & $5.00\times10^{-6}$ & $1.47\times10^{-6}$ \\
 $10$   & $0.9$ & $84\times7$  & $6.12\times10^{-6}$ & $1.12\times10^{-6}$ \\
 $10^3$ & $0.865$ & $96\times7$  & $6.52\times10^{-6}$ & $7.51\times10^{-6}$ \\
 $10^3$ & $0.9$ & $104\times7$ & $9.89\times10^{-6}$ & $2.29\times10^{-6}$ \\
 \end{tabular}
 \end{ruledtabular}
\end{table}

\subsection{Damping crossover}

Table~\ref{tab:damping-brackets} gives the signed damping differences at the endpoints of the crossover brackets. We define $\Delta\gamma=-\operatorname{Im}(\widehat{\omega}_{n,\rm halo}- \widehat{\omega}_{n,\rm Kerr})$. The spread $\varepsilon_n$ is the numerical spread in the complex frequency from the adopted checks. We use it as an upper bound on the spread in the damping rate. Each signed damping difference is larger in magnitude than its estimated spread.

\begin{table*}[!ht]
 \caption{Damping crossover at matched horizon mass and spin, for the Hernquist-like halo. The three pairs are $(\Delta\gamma_n,\varepsilon_n)$, with both entries given in units of $10^{-4}$. The spreads describe the sampled numerical comparisons.}
 \label{tab:damping-brackets}
 \begin{ruledtabular}
 \begin{tabular}{c r r r r r}
 $\mathcal C$ & $M_{\rm halo}/M_{\rm BH}$ & $\chi$ &
 $n=0$ & $n=1$ & $n=2$ \\
 \hline
 $10^{-1}$ & $10$   & $0.865$ & $(-33.622,8.94\times10^{-7})$ & $(-92.315,0.00025)$ & $(-128.784,0.050)$ \\
 $10^{-1}$ & $10$   & $0.9$ & $(+8.381,2.47\times10^{-6})$  & $(+34.960,0.00069)$ & $(+86.915,0.061)$ \\
 $10^{-1}$ & $10^3$ & $0.865$ & $(-31.780,1.12\times10^{-6})$ & $(-86.927,0.00051)$ & $(-120.249,0.075)$ \\
 $10^{-1}$ & $10^3$ & $0.9$ & $(+10.580,7.12\times10^{-7})$ & $(+41.388,0.00035)$ & $(+97.106,0.099)$ \\
 \hline
 $10^{-3}$ & $10$   & $0.794$ & $(-0.40115,0.00035)$ & $(-1.1081,0.041)$ & $(-1.5595,0.119)$ \\
 $10^{-3}$ & $10$   & $0.830$ & $(+0.08036,0.000022)$ & $(+0.3517,0.00020)$ & $(+0.9116,0.078)$ \\
 $10^{-3}$ & $10^3$ & $0.794$ & $(-0.40121,0.00084)$ & $(-1.1156,0.019)$ & $(-1.6536,0.178)$ \\
 $10^{-3}$ & $10^3$ & $0.830$ & $(+0.08046,0.000010)$ & $(+0.3517,0.0011)$ & $(+0.9123,0.046)$ \\
 \end{tabular}
 \end{ruledtabular}
\end{table*}

\subsection{Weakest halo and paired Kerr control}

At $\mathcal C=10^{-6}$, the paired collocation checks of Eq.~\eqref{eq:paired-bias} use two equilibria. One is represented by $64\times6$ spectral corrections to analytic Kerr and the other by $96\times7$ full metric fields on a stretched radial chart. On each equilibrium we use wave grids $182\times5$, $216\times6$, and $204\times6$, with outer contour parameters $50M_{\rm BH}$, $70M_{\rm BH}$, and $85M_{\rm BH}$, respectively. The angles are $1.19$, $1.16$, and $1.22$ radians. The control in Eq.~\eqref{eq:paired-bias} is the local Kerr geometry used for the numerical subtraction. The physical comparison in Fig.~\ref{fig:dilute} uses Kerr at the target horizon mass and spin.

For $n=2$ on the $64\times6$ equilibrium and the $182\times5$ wave grid, the uncorrected halo frequency differs from the discrete control by $\widehat{\omega}_{n,\rm halo}^{D}-\widehat{\omega}_{n,\rm ctrl}^{D} \simeq(-0.3508+0.1709i)\times10^{-6}$. The finite-grid bias of the control, $\widehat{\omega}_{n,\rm ctrl}^{D}- \widehat{\omega}_{n,\rm ctrl}^{\rm exact}$, is $(0.2436-0.3874i)\times10^{-6}$ in the same run. The spread of the six corrected collocation poles for this overtone exceeds the physical shift. We adopt the frequencies from radial matching with the leading horizon behavior factored out. These checks use both equilibrium representations and three or four polar nodes with ray angles $1.10$ and $1.22$ radians. Table~\ref{tab:weak-paired-checks} gives the shifts, the spreads within each group of checks, and the differences between the paired and matching estimates. For $n=2$ the matching spread is about $1.3\%$ of the complex shift and $3.1\%$ of its imaginary component. These comparisons test the resolution of the small shift within the sampled equilibrium and outgoing-wave representations.

\begin{table*}[!ht]
 \caption{Weakest-halo checks at $\mathcal C=10^{-6}$, $\chi=0.598$, and $M_{\rm halo}/M_{\rm BH}=10$. The adopted shift is from radial matching relative to the Kerr pole at matched horizon mass and spin. The two middle columns give the archived spreads of the paired collocation and matching runs. The last column is the magnitude of the difference of their reported central poles. All entries use $\widehat{\omega}_n=M_{\rm BH}\omega_n$.}
 \label{tab:weak-paired-checks}
 \begin{ruledtabular}
 \begin{tabular}{c c r r r}
 $n$ & Adopted $\Delta\widehat{\omega}_n/10^{-6}$ & Paired spread &
 Matching spread & Central-pole difference \\
 \hline
 $0$ & $-1.6443+0.1497i$ & $7.01\times10^{-10}$ & $1.06\times10^{-9}$ & $4.98\times10^{-10}$ \\
 $1$ & $-1.6457+0.4459i$ & $4.73\times10^{-8}$  & $1.22\times10^{-9}$ & $2.88\times10^{-9}$ \\
 $2$ & $-1.6453+0.7324i$ & $4.97\times10^{-6}$  & $2.24\times10^{-8}$ & $1.47\times10^{-7}$ \\
 \end{tabular}
 \end{ruledtabular}
\end{table*}

\section{Outgoing-wave propagation through the halo}
\label{app:exterior}

We test $n=0,2$ at $\chi=0.9$ and $M_{\rm halo}/M_{\rm BH}=10$ for $a_0/M_{\rm BH}=10^2,10^4$. We propagate through the halo by evaluating the mapped Chebyshev fields directly and by using barycentric rational approximants computed with the AAA algorithm on the grid along the real radial axis from the horizon to infinity \cite{Nakatsukasa:2018}.

After angular collocation and factoring the axis behavior, the radial wave equation takes the form $U''+P U'+Q U=0$, where the columns of $U$ span the radial solutions. The matrix logarithmic derivative $Y=U'U^{-1}$ satisfies
\begin{equation}
 Y'=-Y^2-PY-Q.
 \label{eq:exterior-riccati}
\end{equation}
We match the ingoing and outgoing subspaces at a real radius. The ingoing data come from a horizon Frobenius expansion. The outgoing ray $r=r_b+s e^{i\alpha}$ has $\operatorname{Im}(\omega_n e^{i\alpha})>0$. We factor out a local optical phase with asymptotic behavior $e^{i\omega_n[r+2M_{\rm ADM}\ln(r/L)]}/r$ and integrate the remaining logarithmic derivative inwards. For the dilute halo, the ray integrator uses $\ln(1+s/M_{\rm BH})$ as the independent variable.

In exact Kerr at $\chi=0.9$, the compact-halo contour recovers the continued-fraction poles within $5.1\times10^{-12}$ for $n=0$ and $5.8\times10^{-9}$ for $n=2$. On rays to $10^4M_{\rm BH}$ and $3\times10^4M_{\rm BH}$, the residuals at the exact Kerr poles imply local frequency corrections below $3.9\times10^{-10}$.

\begin{table*}[!ht]
 \caption{Full-exterior poles compared with Kerr and with the scan at $\chi=0.9$ and $M_{\rm halo}/M_{\rm BH}=10$. The fundamental uses the direct equilibrium series and the second overtone uses the full-domain rational representation. The ray length is $s_{\rm out}$. The Kerr reference uses matched horizon mass and spin, and $\lvert\Delta_{\rm scan}\rvert$ is the distance from the scan pole.}
 \label{tab:full-exterior}
 \begin{ruledtabular}
 \begin{tabular}{c c l r r r}
 $\mathcal C$ & $n$ & Endpoint & $\widehat{\omega}_{n,\rm full}$ &
 $\widehat{\omega}_{n,\rm full}-\widehat{\omega}_{n,\rm Kerr}$ &
 $\lvert\Delta_{\rm scan}\rvert$ \\
 \hline
 $10^{-1}$ & $0$ & $s_{\rm out}/M_{\rm BH}=330$ & $0.551574289-0.070127395i$ & $-0.230064000-0.000838083i$ & $1.34\times10^{-11}$ \\
 $10^{-1}$ & $2$ & $s_{\rm out}/M_{\rm BH}=450$ & $0.533409177-0.355894562i$ & $-0.237019925-0.008690467i$ & $1.11\times10^{-6}$ \\
 $10^{-3}$ & $0$ & $|r_{\rm out}|/M_{\rm BH}=10^4$ & $0.778345798-0.069479674i$ & $-0.003292491-0.000190362i$ & $4.87\times10^{-9}$ \\
 $10^{-3}$ & $2$ & $|r_{\rm out}|/M_{\rm BH}=3\times10^4$ & $0.767028077-0.348226825i$ & $-0.003401025-0.001022731i$ & $5.25\times10^{-6}$ \\
 \end{tabular}
 \end{ruledtabular}
\end{table*}

For $\mathcal C=10^{-1}$, increasing the direct-series ray length from $130M_{\rm BH}$ to $1150M_{\rm BH}$ moves the second overtone by only $4.4\times10^{-10}$. Refining the equilibrium from $84\times7$ to $104\times8$ moves it by $4.5\times10^{-4}$, with further nonmonotone variation at $124\times9$. The real-axis metric fields agree much more closely. High-degree Chebyshev terms amplify small differences at complex radii. Full-domain rational fits give second overtones within $5.3\times10^{-7}$ across the three grids and five fits. On the $104\times8$ equilibrium the fitted fields agree with held-out real samples to within $9.5\times10^{-13}$.

For $\mathcal C=10^{-3}$, moving the endpoint from $100M_{\rm BH}$ to $3a_0$ changes the direct-series fundamental by less than $2\times10^{-13}$. For $n=2$, moving it from $60M_{\rm BH}$ to $a_0$ shifts the direct-series result by $1.45\times10^{-10}$. Changing to the near-zone fit at the same $60M_{\rm BH}$ endpoint shifts the pole by $6.4\times10^{-5}$. With the rational fit to the full $110\times8$ equilibrium, moving the endpoint from $100M_{\rm BH}$ to $3a_0$ changes the pole by $2.3\times10^{-9}$, and changing the angle from $0.65$ to $0.75$ radians at $3a_0$ changes it by $3.2\times10^{-6}$. A separate check that joins a fitted inner ray at $60M_{\rm BH}$ to the direct-series exterior by matching radial flux gives $\widehat{\omega}_2=0.767025412-0.348222301i$ at $a_0$. A second run joins at $80M_{\rm BH}$ and starts at $10a_0$ with zero logarithmic derivative of the phase-factored amplitude. Both frequencies lie within $1.4\times10^{-11}$ of the short fitted result at $60M_{\rm BH}$.

The full-domain fits recover the scan frequencies within the numerical spreads. The direct series preserve the signs of the shifts from Kerr and change the overtone damping shifts by several percent. For the four modes in Table~\ref{tab:full-exterior}, the overtone frequencies are more sensitive to the continuation of the metric into the complex plane than to the treatment of the far halo.

\section{Equilibrium parameters}
\label{sec:equilibrium-catalogue}

\begin{table*}[!ht]
 \caption{Equilibrium configurations for rotating BHs in Hernquist-like halos and their static limits \cite{Fernandes:2025osu}. All quantities use the horizon Smarr mass to set $M_{\rm BH}=1$. The halo mass parameter $\mathcal M$ is the input in Eq.~\eqref{eq:density}, and $r_H$ is the quasi-isotropic coordinate radius. For multidomain calculations, $N_x$ is the number of nodes per radial panel and parentheses give the number of panels. Static validation entries use the archived $24\times4$ fits.}
 \label{tab:equilibrium-catalogue}
 \small
 \setlength{\tabcolsep}{4.5pt}
 \renewcommand{\arraystretch}{0.91}
 \begin{ruledtabular}
 \begin{tabular}{r r r r r r r r r c}
 $\chi$ & $M_{\rm halo}/M_{\rm BH}$ & $a_0/M_{\rm BH}$ & $\mathcal C$ &
 $\mathcal M/M_{\rm BH}$ & $r_H/M_{\rm BH}$ & $M_{\rm BH}\Omega_H$ &
 $M_{\rm BH}\kappa$ & $A_H/M_{\rm BH}^2$ & $N_x\times N_\theta$ \\
 \hline
 \multicolumn{10}{l}{\textit{Spin scan}} \\
 $0.010$ & $10$ & $100$ & $\smash[t]{10^{-1}}$ & $9.99786$ & $0.501776$ & $0.001717$ & $0.207054$ & $60.68910$ & $64\times6$ \\
 $0.206$ & $10$ & $100$ & $\smash[t]{10^{-1}}$ & $9.99305$ & $0.494451$ & $0.035606$ & $0.205435$ & $60.27213$ & $64\times6$ \\
 $0.402$ & $10$ & $100$ & $\smash[t]{10^{-1}}$ & $9.97907$ & $0.473300$ & $0.070809$ & $0.200632$ & $59.06800$ & $64\times6$ \\
 $0.598$ & $10$ & $100$ & $\smash[t]{10^{-1}}$ & $9.95451$ & $0.436581$ & $0.108942$ & $0.191812$ & $56.97776$ & $64\times6$ \\
 $0.794$ & $10$ & $100$ & $\smash[t]{10^{-1}}$ & $9.91615$ & $0.380487$ & $0.152630$ & $0.177008$ & $53.78609$ & $64\times6$ \\
 $0.830$ & $10$ & $100$ & $\smash[t]{10^{-1}}$ & $9.90714$ & $0.367530$ & $0.161606$ & $0.173333$ & $53.04943$ & $88\times6$ \\
 $0.865$ & $10$ & $100$ & $\smash[t]{10^{-1}}$ & $9.89763$ & $0.353978$ & $0.170720$ & $0.169378$ & $52.27933$ & $88\times7$ \\
 $0.9$ & $10$ & $100$ & $\smash[t]{10^{-1}}$ & $9.88732$ & $0.339393$ & $0.180272$ & $0.164986$ & $51.45100$ & $84\times7$ \\
 \noalign{\vskip 2pt}
 $0.010$ & $1000$ & $10000$ & $\smash[t]{10^{-1}}$ & $999.999$ & $0.500423$ & $0.001687$ & $0.205374$ & $61.18556$ & $64\times6$ \\
 $0.206$ & $1000$ & $10000$ & $\smash[t]{10^{-1}}$ & $999.994$ & $0.493222$ & $0.035008$ & $0.203883$ & $60.74612$ & $64\times6$ \\
 $0.402$ & $1000$ & $10000$ & $\smash[t]{10^{-1}}$ & $999.979$ & $0.472366$ & $0.069777$ & $0.199440$ & $59.47334$ & $64\times6$ \\
 $0.598$ & $1000$ & $10000$ & $\smash[t]{10^{-1}}$ & $999.953$ & $0.435906$ & $0.107825$ & $0.191200$ & $57.24818$ & $64\times6$ \\
 $0.794$ & $1000$ & $10000$ & $\smash[t]{10^{-1}}$ & $999.913$ & $0.379388$ & $0.152329$ & $0.177079$ & $53.79853$ & $64\times6$ \\
 $0.830$ & $1000$ & $10000$ & $\smash[t]{10^{-1}}$ & $999.905$ & $0.366149$ & $0.161659$ & $0.173506$ & $52.99039$ & $96\times7$ \\
 $0.865$ & $1000$ & $10000$ & $\smash[t]{10^{-1}}$ & $999.895$ & $0.352208$ & $0.171221$ & $0.169623$ & $52.13940$ & $96\times7$ \\
 $0.9$ & $1000$ & $10000$ & $\smash[t]{10^{-1}}$ & $999.884$ & $0.337081$ & $0.181356$ & $0.165265$ & $51.21602$ & $104\times7$ \\
 \noalign{\vskip 2pt}
 $0.010$ & $10$ & $10000$ & $\smash[t]{10^{-3}}$ & $10$ & $0.499976$ & $0.002490$ & $0.249495$ & $50.36475$ & $64\times6$ \\
 $0.206$ & $10$ & $10000$ & $\smash[t]{10^{-3}}$ & $9.99993$ & $0.489320$ & $0.051848$ & $0.246807$ & $49.82807$ & $64\times6$ \\
 $0.402$ & $10$ & $10000$ & $\smash[t]{10^{-3}}$ & $9.99975$ & $0.457996$ & $0.104488$ & $0.238561$ & $48.25046$ & $64\times6$ \\
 $0.598$ & $10$ & $10000$ & $\smash[t]{10^{-3}}$ & $9.9994$ & $0.401193$ & $0.165229$ & $0.222145$ & $45.38958$ & $64\times6$ \\
 $0.794$ & $10$ & $10000$ & $\smash[t]{10^{-3}}$ & $9.99883$ & $0.304993$ & $0.245601$ & $0.189059$ & $40.54444$ & $126\times8$ \\
 $0.830$ & $10$ & $10000$ & $\smash[t]{10^{-3}}$ & $9.99868$ & $0.280113$ & $0.264924$ & $0.179174$ & $39.29136$ & $104\times7$ \\
 $0.865$ & $10$ & $10000$ & $\smash[t]{10^{-3}}$ & $9.99851$ & $0.252372$ & $0.286275$ & $0.167382$ & $37.89417$ & $100\times8$ \\
 $0.9$ & $10$ & $10000$ & $\smash[t]{10^{-3}}$ & $9.99831$ & $0.219795$ & $0.311339$ & $0.152373$ & $36.25343$ & $110\times8$ \\
 \noalign{\vskip 2pt}
 $0.010$ & $1000$ & $10^{6}$ & $\smash[t]{10^{-3}}$ & $999.998$ & $0.499975$ & $0.002490$ & $0.249494$ & $50.36484$ & $64\times6$ \\
 $0.206$ & $1000$ & $10^{6}$ & $\smash[t]{10^{-3}}$ & $999.997$ & $0.489319$ & $0.051848$ & $0.246807$ & $49.82815$ & $64\times6$ \\
 $0.402$ & $1000$ & $10^{6}$ & $\smash[t]{10^{-3}}$ & $999.995$ & $0.457996$ & $0.104488$ & $0.238561$ & $48.25051$ & $64\times6$ \\
 $0.598$ & $1000$ & $10^{6}$ & $\smash[t]{10^{-3}}$ & $999.988$ & $0.401193$ & $0.165229$ & $0.222145$ & $45.38958$ & $64\times6$ \\
 $0.794$ & $1000$ & $10^{6}$ & $\smash[t]{10^{-3}}$ & $999.939$ & $0.304992$ & $0.245602$ & $0.189059$ & $40.54432$ & $64\times6$ \\
 $0.830$ & $1000$ & $10^{6}$ & $\smash[t]{10^{-3}}$ & $999.998$ & $0.280111$ & $0.264926$ & $0.179174$ & $39.29117$ & $96\times6$ \\
 $0.865$ & $1000$ & $10^{6}$ & $\smash[t]{10^{-3}}$ & $999.997$ & $0.252370$ & $0.286278$ & $0.167381$ & $37.89392$ & $96\times7$ \\
 $0.9$ & $1000$ & $10^{6}$ & $\smash[t]{10^{-3}}$ & $999.998$ & $0.219791$ & $0.311343$ & $0.152372$ & $36.25309$ & $106\times8$ \\
 \noalign{\vskip 2pt}
 \multicolumn{10}{l}{\textit{Additional compactness scan}} \\
 $0.598$ & $10$ & $316.228$ & $\smash[t]{3.1623\times 10^{-2}}$ & $9.98282$ & $0.413882$ & $0.144378$ & $0.212625$ & $48.89570$ & $64\times6$ \\
 $0.598$ & $10$ & $1000$ & $\smash[t]{10^{-2}}$ & $9.99422$ & $0.405114$ & $0.158718$ & $0.219362$ & $46.41167$ & $64\times6$ \\
 $0.598$ & $10$ & $3162.28$ & $\smash[t]{3.1623\times 10^{-3}}$ & $9.99813$ & $0.402150$ & $0.163634$ & $0.221479$ & $45.63440$ & $64\times6$ \\
 $0.598$ & $10$ & $31622.8$ & $\smash[t]{3.1623\times 10^{-4}}$ & $9.9998$ & $0.400889$ & $0.165737$ & $0.222356$ & $45.31227$ & $64\times6$ \\
 $0.598$ & $10$ & $10^{5}$ & $\smash[t]{10^{-4}}$ & $9.99991$ & $0.400793$ & $0.165899$ & $0.222422$ & $45.28783$ & $64\times6$ \\
 $0.598$ & $10$ & $3.16228\times 10^{5}$ & $\smash[t]{3.1623\times 10^{-5}}$ & $9.99992$ & $0.400762$ & $0.165950$ & $0.222443$ & $45.28011$ & $64\times6$ \\
 $0.598$ & $10$ & $10^{6}$ & $\smash[t]{10^{-5}}$ & $9.99988$ & $0.400753$ & $0.165966$ & $0.222450$ & $45.27767$ & $64\times6$ \\
 $0.598$ & $10$ & $3.16228\times 10^{6}$ & $\smash[t]{3.1623\times 10^{-6}}$ & $9.99981$ & $0.400749$ & $0.165971$ & $0.222452$ & $45.27689$ & $64\times6$ \\
 $0.598$ & $10$ & $10^{7}$ & $\smash[t]{10^{-6}}$ & $9.99969$ & $0.400748$ & $0.165972$ & $0.222453$ & $45.27665$ & $64\times6$ \\
 \noalign{\vskip 2pt}
 \multicolumn{10}{l}{\textit{Rotating equilibrium benchmark}} \\
 $0.635$ & $10$ & $100$ & $\smash[t]{10^{-1}}$ & $9.94847$ & $0.427644$ & $0.116655$ & $0.189566$ & $56.46905$ & $168\times6$ \\
 \noalign{\vskip 2pt}
 \multicolumn{10}{l}{\textit{Slow-spin validation}} \\
 $0.000$ & $10$ & $100$ & $\smash[t]{10^{-1}}$ & $9.99787$ & $0.501793$ & $0.000000$ & $0.207058$ & $60.69008$ & $24\times5\,(4)$ \\
 $0.002$ & $10$ & $100$ & $\smash[t]{10^{-1}}$ & $9.99787$ & $0.501793$ & $0.000343$ & $0.207058$ & $60.69004$ & $24\times5\,(4)$ \\
 $0.005$ & $10$ & $100$ & $\smash[t]{10^{-1}}$ & $9.99787$ & $0.501789$ & $0.000859$ & $0.207057$ & $60.68984$ & $24\times5\,(4)$ \\
 $0.010$ & $10$ & $100$ & $\smash[t]{10^{-1}}$ & $9.99786$ & $0.501776$ & $0.001717$ & $0.207054$ & $60.68910$ & $24\times5\,(4)$ \\
 \noalign{\vskip 2pt}
 \multicolumn{10}{l}{\textit{Static equilibrium validation}} \\
 $0.000$ & $10.0379$ & $100.358$ & $\smash[t]{1.0002\times 10^{-1}}$ & $10.0358$ & $0.501790$ & $0.000000$ & $0.207045$ & $60.69388$ & $24\times4\,(4)$ \\
 $0.000$ & $10$ & $10000$ & $\smash[t]{10^{-3}}$ & $10$ & $0.500000$ & $0.000000$ & $0.249501$ & $50.36601$ & $24\times4\,(6)$ \\
 $0.000$ & $1000.88$ & $10008.8$ & $\smash[t]{10^{-1}}$ & $1000.88$ & $0.500440$ & $0.000000$ & $0.205378$ & $61.18661$ & $24\times4\,(6)$ \\
 $0.000$ & $1000$ & $10^{6}$ & $\smash[t]{10^{-3}}$ & $1000$ & $0.500000$ & $0.000000$ & $0.249501$ & $50.36610$ & $24\times4\,(8)$ \\
 \end{tabular}
 \end{ruledtabular}
\end{table*}

\begin{table*}[p]
 \caption{Equilibrium configurations for the smoothly truncated NFW halos. The first five columns give the target spin, halo mass ratio, scale radius, compactness, and truncation ratio $\tau=r_t/r_s$. The fitted input mass $M_{\rm in}=4\pi\int_0^\infty \rho_\tau(R)R^2\,dR$ sets the normalization of the reference density in Eq.~\eqref{eq:nfw-density}. Horizon quantities and grid sizes are from the finer archived equilibria, in units set by the horizon Smarr mass. The grid column gives the number of radial and polar nodes per panel, with the number of radial panels in parentheses.}
 \label{tab:nfw-equilibrium-catalogue}
 \small
 \setlength{\tabcolsep}{3.5pt}
 \renewcommand{\arraystretch}{0.91}
 \begin{ruledtabular}
 \begin{tabular}{r r r r r r r r r r c}
 $\chi$ & $M_{\rm halo}/M_{\rm BH}$ & $r_s/M_{\rm BH}$ & $\mathcal C$ & $\tau$ &
 $M_{\rm in}/M_{\rm BH}$ & $r_H/M_{\rm BH}$ & $M_{\rm BH}\Omega_H$ &
 $M_{\rm BH}\kappa$ & $A_H/M_{\rm BH}^2$ & $N_x\times N_\theta$ \\
 \hline
 \multicolumn{11}{l}{\textit{Spin scan}} \\
 $0.010$ & $10$ & $100$ & $\smash[t]{10^{-1}}$ & $10$ & $10.057$ & $0.500700$ & $0.002004$ & $0.223770$ & $56.15522$ & $28\times6\,(4)$ \\
 $0.206$ & $10$ & $100$ & $\smash[t]{10^{-1}}$ & $10$ & $10.0529$ & $0.492142$ & $0.041627$ & $0.221794$ & $55.68627$ & $28\times6\,(4)$ \\
 $0.402$ & $10$ & $100$ & $\smash[t]{10^{-1}}$ & $10$ & $10.0409$ & $0.467250$ & $0.083223$ & $0.215851$ & $54.32226$ & $28\times6\,(4)$ \\
 $0.598$ & $10$ & $100$ & $\smash[t]{10^{-1}}$ & $10$ & $10.0196$ & $0.423305$ & $0.129402$ & $0.204600$ & $51.91369$ & $28\times6\,(4)$ \\
 $0.794$ & $10$ & $100$ & $\smash[t]{10^{-1}}$ & $10$ & $9.98547$ & $0.353704$ & $0.185082$ & $0.184474$ & $48.09873$ & $28\times6\,(4)$ \\
 $0.830$ & $10$ & $100$ & $\smash[t]{10^{-1}}$ & $10$ & $9.97723$ & $0.337047$ & $0.197115$ & $0.179174$ & $47.18591$ & $28\times6\,(4)$ \\
 $0.865$ & $10$ & $100$ & $\smash[t]{10^{-1}}$ & $10$ & $9.96841$ & $0.319320$ & $0.209625$ & $0.173303$ & $46.21466$ & $28\times6\,(4)$ \\
 $0.9$ & $10$ & $100$ & $\smash[t]{10^{-1}}$ & $10$ & $9.95868$ & $0.299835$ & $0.223116$ & $0.166557$ & $45.14736$ & $28\times6\,(4)$ \\
 \noalign{\vskip 2pt}
 $0.010$ & $1000$ & $10000$ & $\smash[t]{10^{-1}}$ & $10$ & $1000.06$ & $0.500123$ & $0.001996$ & $0.223364$ & $56.25747$ & $28\times6\,(6)$ \\
 $0.206$ & $1000$ & $10000$ & $\smash[t]{10^{-1}}$ & $10$ & $1000.05$ & $0.491599$ & $0.041466$ & $0.221442$ & $55.77831$ & $28\times6\,(6)$ \\
 $0.402$ & $1000$ & $10000$ & $\smash[t]{10^{-1}}$ & $10$ & $1000.04$ & $0.466770$ & $0.082995$ & $0.215654$ & $54.38266$ & $28\times6\,(6)$ \\
 $0.598$ & $1000$ & $10000$ & $\smash[t]{10^{-1}}$ & $10$ & $1000.02$ & $0.422778$ & $0.129338$ & $0.204634$ & $51.90975$ & $28\times6\,(6)$ \\
 $0.794$ & $1000$ & $10000$ & $\smash[t]{10^{-1}}$ & $10$ & $999.985$ & $0.352529$ & $0.185861$ & $0.184681$ & $47.96071$ & $28\times6\,(6)$ \\
 $0.830$ & $1000$ & $10000$ & $\smash[t]{10^{-1}}$ & $10$ & $999.977$ & $0.335570$ & $0.198227$ & $0.179362$ & $47.00736$ & $28\times6\,(6)$ \\
 $0.865$ & $1000$ & $10000$ & $\smash[t]{10^{-1}}$ & $10$ & $999.968$ & $0.317438$ & $0.211162$ & $0.173431$ & $45.98805$ & $28\times6\,(6)$ \\
 $0.9$ & $1000$ & $10000$ & $\smash[t]{10^{-1}}$ & $10$ & $999.958$ & $0.297386$ & $0.225224$ & $0.166558$ & $44.86079$ & $28\times6\,(6)$ \\
 \noalign{\vskip 2pt}
 $0.010$ & $10$ & $10000$ & $\smash[t]{10^{-3}}$ & $10$ & $10.0006$ & $0.499975$ & $0.002494$ & $0.249710$ & $50.32141$ & $28\times6\,(6)$ \\
 $0.206$ & $10$ & $10000$ & $\smash[t]{10^{-3}}$ & $10$ & $10.0005$ & $0.489301$ & $0.051939$ & $0.247015$ & $49.78425$ & $28\times6\,(6)$ \\
 $0.402$ & $10$ & $10000$ & $\smash[t]{10^{-3}}$ & $10$ & $10.0004$ & $0.457920$ & $0.104676$ & $0.238746$ & $48.20510$ & $28\times6\,(6)$ \\
 $0.598$ & $10$ & $10000$ & $\smash[t]{10^{-3}}$ & $10$ & $10.0001$ & $0.401002$ & $0.165549$ & $0.222278$ & $45.34082$ & $28\times6\,(6)$ \\
 $0.794$ & $10$ & $10000$ & $\smash[t]{10^{-3}}$ & $10$ & $9.99968$ & $0.304548$ & $0.246161$ & $0.189051$ & $40.48704$ & $28\times6\,(6)$ \\
 $0.830$ & $10$ & $10000$ & $\smash[t]{10^{-3}}$ & $10$ & $9.99956$ & $0.279583$ & $0.265563$ & $0.179112$ & $39.23075$ & $28\times6\,(6)$ \\
 $0.865$ & $10$ & $10000$ & $\smash[t]{10^{-3}}$ & $10$ & $9.99944$ & $0.251733$ & $0.287015$ & $0.167244$ & $37.82924$ & $28\times6\,(6)$ \\
 $0.9$ & $10$ & $10000$ & $\smash[t]{10^{-3}}$ & $10$ & $9.99929$ & $0.218999$ & $0.312223$ & $0.152121$ & $36.18203$ & $28\times6\,(6)$ \\
 \noalign{\vskip 2pt}
 $0.010$ & $1000$ & $10^{6}$ & $\smash[t]{10^{-3}}$ & $10$ & $1000$ & $0.499975$ & $0.002494$ & $0.249710$ & $50.32142$ & $28\times6\,(8)$ \\
 $0.206$ & $1000$ & $10^{6}$ & $\smash[t]{10^{-3}}$ & $10$ & $1000$ & $0.489301$ & $0.051939$ & $0.247015$ & $49.78425$ & $28\times6\,(8)$ \\
 $0.402$ & $1000$ & $10^{6}$ & $\smash[t]{10^{-3}}$ & $10$ & $1000$ & $0.457920$ & $0.104676$ & $0.238746$ & $48.20510$ & $28\times6\,(8)$ \\
 $0.598$ & $1000$ & $10^{6}$ & $\smash[t]{10^{-3}}$ & $10$ & $1000$ & $0.401001$ & $0.165550$ & $0.222278$ & $45.34080$ & $28\times6\,(8)$ \\
 $0.794$ & $1000$ & $10^{6}$ & $\smash[t]{10^{-3}}$ & $10$ & $1000$ & $0.304547$ & $0.246162$ & $0.189051$ & $40.48697$ & $28\times6\,(8)$ \\
 $0.830$ & $1000$ & $10^{6}$ & $\smash[t]{10^{-3}}$ & $10$ & $1000$ & $0.279582$ & $0.265564$ & $0.179112$ & $39.23067$ & $28\times6\,(8)$ \\
 $0.865$ & $1000$ & $10^{6}$ & $\smash[t]{10^{-3}}$ & $10$ & $999.999$ & $0.251731$ & $0.287016$ & $0.167244$ & $37.82913$ & $28\times6\,(8)$ \\
 $0.9$ & $1000$ & $10^{6}$ & $\smash[t]{10^{-3}}$ & $10$ & $999.999$ & $0.218998$ & $0.312225$ & $0.152121$ & $36.18189$ & $28\times6\,(8)$ \\
 \noalign{\vskip 2pt}
 \multicolumn{11}{l}{\textit{Additional compactness scan}} \\
 $0.598$ & $10$ & $316.228$ & $\smash[t]{3.1623\times 10^{-2}}$ & $10$ & $10.0045$ & $0.408497$ & $0.153157$ & $0.216849$ & $47.33479$ & $28\times6\,(5)$ \\
 $0.598$ & $10$ & $1000$ & $\smash[t]{10^{-2}}$ & $10$ & $10.0013$ & $0.403260$ & $0.161788$ & $0.220695$ & $45.92218$ & $28\times6\,(5)$ \\
 $0.598$ & $10$ & $3162.28$ & $\smash[t]{3.1623\times 10^{-3}}$ & $10$ & $10.0004$ & $0.401548$ & $0.164637$ & $0.221899$ & $45.48006$ & $28\times6\,(5)$ \\
 $0.598$ & $10$ & $31622.8$ & $\smash[t]{3.1623\times 10^{-4}}$ & $10$ & $10$ & $0.400828$ & $0.165839$ & $0.222398$ & $45.29686$ & $28\times6\,(6)$ \\
 $0.598$ & $10$ & $100000$ & $\smash[t]{10^{-4}}$ & $10$ & $10$ & $0.400773$ & $0.165931$ & $0.222435$ & $45.28296$ & $32\times6\,(7)$ \\
 $0.598$ & $10$ & $316228$ & $\smash[t]{3.1623\times 10^{-5}}$ & $10$ & $10$ & $0.400756$ & $0.165960$ & $0.222447$ & $45.27857$ & $32\times6\,(8)$ \\
 $0.598$ & $10$ & $10^{6}$ & $\smash[t]{10^{-5}}$ & $10$ & $10$ & $0.400751$ & $0.165969$ & $0.222451$ & $45.27718$ & $32\times6\,(8)$ \\
 $0.598$ & $10$ & $3.16228\times 10^{6}$ & $\smash[t]{3.1623\times 10^{-6}}$ & $10$ & $10$ & $0.400749$ & $0.165972$ & $0.222452$ & $45.27674$ & $32\times6\,(8)$ \\
 $0.598$ & $10$ & $10^{7}$ & $\smash[t]{10^{-6}}$ & $10$ & $10$ & $0.400748$ & $0.165973$ & $0.222453$ & $45.27660$ & $32\times6\,(9)$ \\
 \noalign{\vskip 2pt}
 \multicolumn{11}{l}{\textit{Truncation-radius checks}} \\
 $0.598$ & $10$ & $100$ & $\smash[t]{10^{-1}}$ & $5$ & $10.0293$ & $0.429852$ & $0.119074$ & $0.198440$ & $54.30747$ & $28\times6\,(4)$ \\
 $0.598$ & $10$ & $100$ & $\smash[t]{10^{-1}}$ & $20$ & $10.0139$ & $0.418651$ & $0.136846$ & $0.208709$ & $50.35553$ & $28\times6\,(4)$ \\
 \noalign{\vskip 2pt}
 \multicolumn{11}{l}{\textit{Static validation}} \\
 $0.000$ & $10$ & $100$ & $\smash[t]{10^{-1}}$ & $10$ & $10.057$ & $0.500720$ & $0.000000$ & $0.223775$ & $56.15632$ & $28\times6\,(4)$ \\
 $0.000$ & $1000$ & $10000$ & $\smash[t]{10^{-1}}$ & $10$ & $1000.06$ & $0.500143$ & $0.000000$ & $0.223368$ & $56.25859$ & $28\times6\,(6)$ \\
 $0.000$ & $10$ & $10000$ & $\smash[t]{10^{-3}}$ & $10$ & $10.0006$ & $0.500000$ & $0.000000$ & $0.249716$ & $50.32266$ & $28\times6\,(6)$ \\
 $0.000$ & $1000$ & $10^{6}$ & $\smash[t]{10^{-3}}$ & $10$ & $1000$ & $0.500000$ & $0.000000$ & $0.249716$ & $50.32267$ & $28\times6\,(8)$ \\
 \end{tabular}
 \end{ruledtabular}
\end{table*}

\clearpage
\bibliography{references}

@article{Cardoso:2021wlq,
    author = "Cardoso, Vitor and Destounis, Kyriakos and Duque, Francisco and Macedo, Rodrigo Panosso and Maselli, Andrea",
    title = "{Black holes in galaxies: Environmental impact on gravitational-wave generation and propagation}",
    eprint = "2109.00005",
    archivePrefix = "arXiv",
    primaryClass = "gr-qc",
    doi = "10.1103/PhysRevD.105.L061501",
    journal = "Phys. Rev. D",
    volume = "105",
    number = "6",
    pages = "L061501",
    year = "2022"
}

@article{Cardoso:2022whc,
    author = "Cardoso, Vitor and Destounis, Kyriakos and Duque, Francisco and Panosso Macedo, Rodrigo and Maselli, Andrea",
    title = "{Gravitational Waves from Extreme-Mass-Ratio Systems in Astrophysical Environments}",
    eprint = "2210.01133",
    archivePrefix = "arXiv",
    primaryClass = "gr-qc",
    doi = "10.1103/PhysRevLett.129.241103",
    journal = "Phys. Rev. Lett.",
    volume = "129",
    number = "24",
    pages = "241103",
    year = "2022"
}

@misc{Destounis:2026mft,
    author = "Destounis, Kyriakos and Pezzella, Laura",
    title = "{Quasinormal modes of black holes in astrophysical environments: Rainbow in the dark matter}",
    eprint = "2611.33295",
    archivePrefix = "arXiv",
    primaryClass = "gr-qc",
    month = "11",
    year = "2026"
}

@article{Pezzella:2024tkf,
    author = "Pezzella, Laura and Destounis, Kyriakos and Maselli, Andrea and Cardoso, Vitor",
    title = "{Quasinormal modes of black holes embedded in halos of matter}",
    eprint = "2412.18651",
    archivePrefix = "arXiv",
    primaryClass = "gr-qc",
    doi = "10.1103/PhysRevD.111.064026",
    journal = "Phys. Rev. D",
    volume = "111",
    number = "6",
    pages = "064026",
    year = "2025"
}

@article{Lutfuoglu:2025kqp,
    author = {L{\"u}tf{\"u}o{\u{g}}lu, B. C.},
    title = "{Long-lived quasinormal modes, grey-body factors and absorption cross-section of the black hole immersed in the Hernquist galactic halo}",
    eprint = "2510.25969",
    archivePrefix = "arXiv",
    primaryClass = "gr-qc",
    doi = "10.1016/j.physletb.2025.140082",
    journal = "Phys. Lett. B",
    volume = "872",
    pages = "140082",
    year = "2026"
}

@article{Fernandes:2025osu,
    author = "Fernandes, Pedro G. S. and Cardoso, Vitor",
    title = "{Spinning Black Holes in Astrophysical Environments}",
    eprint = "2507.04389",
    archivePrefix = "arXiv",
    primaryClass = "gr-qc",
    doi = "10.1103/9shv-5d21",
    journal = "Phys. Rev. Lett.",
    volume = "135",
    number = "21",
    pages = "211403",
    year = "2025"
}

@article{Leaver:1985ax,
    author = "Leaver, E. W.",
    title = "{An Analytic representation for the quasi normal modes of Kerr black holes}",
    doi = "10.1098/rspa.1985.0119",
    journal = "Proc. Roy. Soc. Lond. A",
    volume = "402",
    pages = "285--298",
    year = "1985"
}

@article{Cook:2014cta,
    author = "Cook, Gregory B. and Zalutskiy, Maxim",
    title = "{Gravitational perturbations of the Kerr geometry: High-accuracy study}",
    eprint = "1410.7698",
    archivePrefix = "arXiv",
    primaryClass = "gr-qc",
    doi = "10.1103/PhysRevD.90.124021",
    journal = "Phys. Rev. D",
    volume = "90",
    number = "12",
    pages = "124021",
    year = "2014"
}

@article{Yang:2013uba,
    author = "Yang, Huan and Zimmerman, Aaron and Zengino{\u{g}}lu, An{\i}l and Zhang, Fan and Berti, Emanuele and Chen, Yanbei",
    title = "{Quasinormal modes of nearly extremal Kerr spacetimes: spectrum bifurcation and power-law ringdown}",
    eprint = "1307.8086",
    archivePrefix = "arXiv",
    primaryClass = "gr-qc",
    doi = "10.1103/PhysRevD.88.044047",
    journal = "Phys. Rev. D",
    volume = "88",
    number = "4",
    pages = "044047",
    year = "2013"
}

@article{Hernquist:1990be,
    author = "Hernquist, Lars",
    title = "{An Analytical Model for Spherical Galaxies and Bulges}",
    reportNumber = "IASSNS-AST-89-63",
    doi = "10.1086/168845",
    journal = "Astrophys. J.",
    volume = "356",
    pages = "359",
    year = "1990"
}

@article{Nakatsukasa:2018,
   title={The AAA Algorithm for Rational Approximation},
   volume={40},
   ISSN={1095-7197},
   url={http://dx.doi.org/10.1137/16M1106122},
   DOI={10.1137/16m1106122},
   number={3},
   journal={SIAM Journal on Scientific Computing},
   publisher={Society for Industrial & Applied Mathematics (SIAM)},
   author={Nakatsukasa, Yuji and Sète, Olivier and Trefethen, Lloyd N.},
   year={2018},
   month=Jan, pages={A1494–A1522} }

@article{Navarro:1996gj,
    author = "Navarro, Julio F. and Frenk, Carlos S. and White, Simon D. M.",
    title = "{A Universal density profile from hierarchical clustering}",
    eprint = "astro-ph/9611107",
    archivePrefix = "arXiv",
    doi = "10.1086/304888",
    journal = "Astrophys. J.",
    volume = "490",
    pages = "493--508",
    year = "1997"
}

@article{Baltz:2007vq,
    author = "Baltz, Edward A. and Marshall, Phil and Oguri, Masamune",
    title = "{Analytic models of plausible gravitational lens potentials}",
    eprint = "0705.0682",
    archivePrefix = "arXiv",
    primaryClass = "astro-ph",
    reportNumber = "SLAC-PUB-12497",
    doi = "10.1088/1475-7516/2009/01/015",
    journal = "JCAP",
    volume = "01",
    pages = "015",
    year = "2009"
}

@article{Dreyer:2003bv,
    author = "Dreyer, Olaf and Kelly, Bernard J. and Krishnan, Badri and Finn, Lee Samuel and Garrison, David and Lopez-Aleman, Ramon",
    title = "{Black hole spectroscopy: Testing general relativity through gravitational wave observations}",
    eprint = "gr-qc/0309007",
    archivePrefix = "arXiv",
    doi = "10.1088/0264-9381/21/4/003",
    journal = "Class. Quant. Grav.",
    volume = "21",
    number = "4",
    pages = "787--804",
    year = "2004"
}

@article{Berti:2009kk,
    author = "Berti, Emanuele and Cardoso, Vitor and Starinets, Andrei O.",
    title = "{Quasinormal modes of black holes and black branes}",
    eprint = "0905.2975",
    archivePrefix = "arXiv",
    primaryClass = "gr-qc",
    doi = "10.1088/0264-9381/26/16/163001",
    journal = "Class. Quant. Grav.",
    volume = "26",
    number = "16",
    pages = "163001",
    year = "2009"
}

@article{LIGOScientific:2025wao,
    author = "Abac, A. G. and others",
    collaboration = "LIGO Scientific, Virgo, KAGRA",
    title = "{Black Hole Spectroscopy and Tests of General Relativity with GW250114}",
    eprint = "2509.08099",
    archivePrefix = "arXiv",
    primaryClass = "gr-qc",
    reportNumber = "LIGO P2500461",
    doi = "10.1103/6c61-fm1n",
    journal = "Phys. Rev. Lett.",
    volume = "136",
    number = "4",
    pages = "041403",
    year = "2026"
}

@article{Destounis:2025tjn,
    author = "Destounis, Kyriakos and Fernandes, Pedro G. S.",
    title = "{Environmentally induced chaos: Extreme-mass-ratio systems of rotating black holes in astrophysical environments}",
    eprint = "2508.20191",
    archivePrefix = "arXiv",
    primaryClass = "gr-qc",
    doi = "10.1103/slvg-d6mh",
    journal = "Phys. Rev. D",
    volume = "113",
    number = "4",
    pages = "044040",
    year = "2026"
}

@inproceedings{Destounis:2023ruj,
    author = "Destounis, Kyriakos and Duque, Francisco",
    title = "{Black-hole spectroscopy: quasinormal modes, ringdown stability and the pseudospectrum}",
    eprint = "2308.16227",
    archivePrefix = "arXiv",
    primaryClass = "gr-qc",
    doi = "10.1007/978-3-031-55098-0_6",
    month = "8",
    year = "2023"
}

@article{Berti:2025hly,
    author = "Berti, Emanuele and others",
    editor = "Berti, Emanuele and Cardoso, Vitor and Carullo, Gregorio",
    title = "{Black hole spectroscopy: from theory to experiment}",
    eprint = "2505.23895",
    archivePrefix = "arXiv",
    primaryClass = "gr-qc",
    reportNumber = "RUP-25-10; YITP-25-64; RIKEN-iTHEMS-Report-25",
    doi = "10.1088/1361-6382/ae59e2",
    journal = "Class. Quant. Grav.",
    volume = "43",
    number = "12",
    pages = "123001",
    year = "2026"
}

@article{Berti:2005ys,
    author = "Berti, Emanuele and Cardoso, Vitor and Will, Clifford M.",
    title = "{On gravitational-wave spectroscopy of massive black holes with the space interferometer LISA}",
    eprint = "gr-qc/0512160",
    archivePrefix = "arXiv",
    doi = "10.1103/PhysRevD.73.064030",
    journal = "Phys. Rev. D",
    volume = "73",
    pages = "064030",
    year = "2006"
}

@article{Giesler:2019uxc,
    author = "Giesler, Matthew and Isi, Maximiliano and Scheel, Mark A. and Teukolsky, Saul",
    title = "{Black Hole Ringdown: The Importance of Overtones}",
    eprint = "1903.08284",
    archivePrefix = "arXiv",
    primaryClass = "gr-qc",
    doi = "10.1103/PhysRevX.9.041060",
    journal = "Phys. Rev. X",
    volume = "9",
    number = "4",
    pages = "041060",
    year = "2019"
}

@article{Barausse:2014tra,
    author = "Barausse, Enrico and Cardoso, Vitor and Pani, Paolo",
    title = "{Can environmental effects spoil precision gravitational-wave astrophysics?}",
    eprint = "1404.7149",
    archivePrefix = "arXiv",
    primaryClass = "gr-qc",
    doi = "10.1103/PhysRevD.89.104059",
    journal = "Phys. Rev. D",
    volume = "89",
    number = "10",
    pages = "104059",
    year = "2014"
}

@article{Jaramillo:2020tuu,
    author = "Jaramillo, Jos{\'e} Luis and Panosso Macedo, Rodrigo and Al Sheikh, Lamis",
    title = "{Pseudospectrum and Black Hole Quasinormal Mode Instability}",
    eprint = "2004.06434",
    archivePrefix = "arXiv",
    primaryClass = "gr-qc",
    doi = "10.1103/PhysRevX.11.031003",
    journal = "Phys. Rev. X",
    volume = "11",
    number = "3",
    pages = "031003",
    year = "2021"
}

@article{Cheung:2021bol,
    author = "Cheung, Mark Ho-Yeuk and Destounis, Kyriakos and Macedo, Rodrigo Panosso and Berti, Emanuele and Cardoso, Vitor",
    title = "{Destabilizing the Fundamental Mode of Black Holes: The Elephant and the Flea}",
    eprint = "2111.05415",
    archivePrefix = "arXiv",
    primaryClass = "gr-qc",
    doi = "10.1103/PhysRevLett.128.111103",
    journal = "Phys. Rev. Lett.",
    volume = "128",
    number = "11",
    pages = "111103",
    year = "2022"
}

@article{Rosato:2024arw,
    author = "Rosato, Romeo Felice and Destounis, Kyriakos and Pani, Paolo",
    title = "{Ringdown stability: Graybody factors as stable gravitational-wave observables}",
    eprint = "2406.01692",
    archivePrefix = "arXiv",
    primaryClass = "gr-qc",
    doi = "10.1103/PhysRevD.110.L121501",
    journal = "Phys. Rev. D",
    volume = "110",
    number = "12",
    pages = "L121501",
    year = "2024"
}

@article{Spieksma:2024voy,
    author = "Spieksma, Thomas F. M. and Cardoso, Vitor and Carullo, Gregorio and Della Rocca, Matteo and Duque, Francisco",
    title = "{Black Hole Spectroscopy in Environments: Detectability Prospects}",
    eprint = "2409.05950",
    archivePrefix = "arXiv",
    primaryClass = "gr-qc",
    doi = "10.1103/PhysRevLett.134.081402",
    journal = "Phys. Rev. Lett.",
    volume = "134",
    number = "8",
    pages = "081402",
    year = "2025"
}

@article{Konoplya:2022hbl,
    author = "Konoplya, R. A. and Zhidenko, A.",
    title = "{Solutions of the Einstein Equations for a Black Hole Surrounded by a Galactic Halo}",
    eprint = "2202.02205",
    archivePrefix = "arXiv",
    primaryClass = "gr-qc",
    doi = "10.3847/1538-4357/ac76bc",
    journal = "Astrophys. J.",
    volume = "933",
    number = "2",
    pages = "166",
    year = "2022"
}

@misc{Fernandes:2025lon,
    author = "Fernandes, Pedro G. S. and Cardoso, Vitor",
    title = "{Dark matter and modified gravity: Einstein clusters from a non-minimally coupled vector field}",
    eprint = "2505.00563",
    archivePrefix = "arXiv",
    primaryClass = "gr-qc",
    month = "5",
    year = "2025"
}

@article{Kouniatalis:2025itj,
    author = "Kouniatalis, Gerasimos and Suvorov, Arthur G. and Destounis, Kyriakos",
    title = "{Lensing by black holes within astrophysical environments}",
    eprint = "2508.19333",
    archivePrefix = "arXiv",
    primaryClass = "gr-qc",
    doi = "10.1103/tn1g-7tfj",
    journal = "Phys. Rev. D",
    volume = "112",
    number = "12",
    pages = "124062",
    year = "2025"
}

@article{Destounis:2022obl,
    author = "Destounis, Kyriakos and Kulathingal, Arun and Kokkotas, Kostas D. and Papadopoulos, Georgios O.",
    title = "{Gravitational-wave imprints of compact and galactic-scale environments in extreme-mass-ratio binaries}",
    eprint = "2210.09357",
    archivePrefix = "arXiv",
    primaryClass = "gr-qc",
    doi = "10.1103/PhysRevD.107.084027",
    journal = "Phys. Rev. D",
    volume = "107",
    number = "8",
    pages = "084027",
    year = "2023"
}

@article{Speeney:2022ryg,
    author = "Speeney, Nicholas and Antonelli, Andrea and Baibhav, Vishal and Berti, Emanuele",
    title = "{Impact of relativistic corrections on the detectability of dark-matter spikes with gravitational waves}",
    eprint = "2204.12508",
    archivePrefix = "arXiv",
    primaryClass = "gr-qc",
    doi = "10.1103/PhysRevD.106.044027",
    journal = "Phys. Rev. D",
    volume = "106",
    number = "4",
    pages = "044027",
    year = "2022"
}

@article{Mitra:2025tag,
    author = "Mitra, Soumodeep and Speeney, Nicholas and Chakraborty, Sumanta and Berti, Emanuele",
    title = "{Extreme mass ratio inspirals in rotating dark matter spikes}",
    eprint = "2505.04697",
    archivePrefix = "arXiv",
    primaryClass = "gr-qc",
    doi = "10.1103/ycl1-kx7d",
    journal = "Phys. Rev. D",
    volume = "112",
    number = "4",
    pages = "044030",
    year = "2025"
}

@article{Bhowmik:2026owi,
    author = "Bhowmik, Arkadip and Chowdhury, Avijit and Chakrabarti, Sayan",
    title = "{Ringdown and tide: Fingerprints of dark matter halo profiles}",
    eprint = "2608.07678",
    archivePrefix = "arXiv",
    primaryClass = "gr-qc",
    doi = "10.1103/mvys-wjf4",
    journal = "Phys. Rev. D",
    volume = "114",
    number = "8",
    pages = "084070",
    year = "2026"
}

@article{Mollicone:2024lxy,
    author = "Mollicone, Alessandro and Destounis, Kyriakos",
    title = "{Superradiance of charged black holes embedded in dark matter halos}",
    eprint = "2410.11952",
    archivePrefix = "arXiv",
    primaryClass = "gr-qc",
    doi = "10.1103/PhysRevD.111.024017",
    journal = "Phys. Rev. D",
    volume = "111",
    number = "2",
    pages = "024017",
    year = "2025"
}

@misc{Liang:2026uut,
    author = "Liang, Manjia and Du, Minghui and Diao, Qing and Liang, Bo and Luo, Ziren and Xu, Peng and Qian, Wei-Liang and Tinto, Massimo",
    title = "{Ringdown Signatures of Dehnen Dark Matter Halos: Fluid Modes and Detectability with Space-Based Detectors}",
    eprint = "2605.19121",
    archivePrefix = "arXiv",
    primaryClass = "gr-qc",
    month = "5",
    year = "2026"
}

@misc{Fu:2026upf,
    author = "Fu, Guoyang and Zhou, Jiahao and Zhang, Dan and Wu, Jian-Pin",
    title = "{Quasinormal Modes of a Black Hole in a Dehnen-Type Dark Matter Halo with Radial Pressure}",
    eprint = "2611.15256",
    archivePrefix = "arXiv",
    primaryClass = "gr-qc",
    month = "11",
    year = "2026"
}

@article{Xu:2018wow,
    author = "Xu, Zhaoyi and Hou, Xian and Gong, Xiaobo and Wang, Jiancheng",
    title = "{Black Hole Space-time In Dark Matter Halo}",
    eprint = "1803.00767",
    archivePrefix = "arXiv",
    primaryClass = "gr-qc",
    doi = "10.1088/1475-7516/2018/09/038",
    journal = "JCAP",
    volume = "09",
    pages = "038",
    year = "2018"
}

@article{Liu:2022ygf,
    author = {Liu, Dong and Yang, Yi and {\"O}vg{\"u}n, Ali and Long, Zheng-Wen and Xu, Zhaoyi},
    title = "{Gravitational ringing and superradiant instabilities of the Kerr-like black holes in a dark matter halo}",
    eprint = "2204.11563",
    archivePrefix = "arXiv",
    primaryClass = "gr-qc",
    doi = "10.1140/epjc/s10052-023-11739-w",
    journal = "Eur. Phys. J. C",
    volume = "83",
    number = "7",
    pages = "565",
    year = "2023"
}

@article{Wang:2026dte,
    author = "Wang, Yu and Liu, Meilin and Xu, Haiguang",
    title = "{Quasinormal modes of a Kerr black hole embedded in a King-type cored dark matter halo}",
    doi = "10.1140/epjc/s10052-026-16022-2",
    journal = "Eur. Phys. J. C",
    volume = "86",
    number = "7",
    pages = "782",
    year = "2026"
}

@misc{Xu:2026qrg,
    author = "Xu, Qi-Xuan and Destounis, Kyriakos and Guo, Yin-Da and Brito, Richard and May, Taillte",
    title = "{Chaotic signatures in extreme-mass-ratio systems surrounded by bosonic environments}",
    eprint = "2610.02317",
    archivePrefix = "arXiv",
    primaryClass = "gr-qc",
    month = "10",
    year = "2026"
}

@article{Fernandes:2022gde,
    author = "Fernandes, Pedro G. S. and Mulryne, David J.",
    title = "{A new approach and code for spinning black holes in modified gravity}",
    eprint = "2212.07293",
    archivePrefix = "arXiv",
    primaryClass = "gr-qc",
    doi = "10.1088/1361-6382/ace232",
    journal = "Class. Quant. Grav.",
    volume = "40",
    number = "16",
    pages = "165001",
    year = "2023"
}

@article{vanderSteen:2026qva,
    author = "van der Steen, Tom and Maenaut, Simon and Husken, Stef J. B. and Fernandes, Pedro G. S. and Jockwer, Maxim D. and Cardoso, Vitor and Hertog, Thomas and Li, Tjonnie G. F.",
    title = "{Ringing of rapidly rotating black holes in effective field theory}",
    eprint = "2604.11755",
    archivePrefix = "arXiv",
    primaryClass = "gr-qc",
    doi = "10.1103/xq7z-gh6p",
    journal = "Phys. Rev. D",
    volume = "114",
    number = "4",
    pages = "044087",
    year = "2026"
}

@article{Jusufi:2022jxu,
    author = "Jusufi, Kimet",
    title = "{Black holes surrounded by Einstein clusters as models of dark matter fluid}",
    eprint = "2202.00010",
    archivePrefix = "arXiv",
    primaryClass = "gr-qc",
    doi = "10.1140/epjc/s10052-023-11264-w",
    journal = "Eur. Phys. J. C",
    volume = "83",
    number = "2",
    pages = "103",
    year = "2023"
}

@article{Figueiredo:2023gas,
    author = "Figueiredo, Enzo and Maselli, Andrea and Cardoso, Vitor",
    title = "{Black holes surrounded by generic dark matter profiles: Appearance and gravitational-wave emission}",
    eprint = "2303.08183",
    archivePrefix = "arXiv",
    primaryClass = "gr-qc",
    doi = "10.1103/PhysRevD.107.104033",
    journal = "Phys. Rev. D",
    volume = "107",
    number = "10",
    pages = "104033",
    year = "2023"
}

@article{Speeney:2024mas,
    author = "Speeney, Nicholas and Berti, Emanuele and Cardoso, Vitor and Maselli, Andrea",
    title = "{Black holes surrounded by generic matter distributions: Polar perturbations and energy flux}",
    eprint = "2401.00932",
    archivePrefix = "arXiv",
    primaryClass = "gr-qc",
    doi = "10.1103/PhysRevD.109.084068",
    journal = "Phys. Rev. D",
    volume = "109",
    number = "8",
    pages = "084068",
    year = "2024"
}

@article{Shen:2023erj,
    author = "Shen, Zibo and Wang, Anzhong and Gong, Yungui and Yin, Shaoyu",
    title = "{Analytical models of supermassive black holes in galaxies surrounded by dark matter halos}",
    eprint = "2311.12259",
    archivePrefix = "arXiv",
    primaryClass = "gr-qc",
    doi = "10.1016/j.physletb.2024.138797",
    journal = "Phys. Lett. B",
    volume = "855",
    pages = "138797",
    year = "2024"
}

@article{Shen:2024qbb,
    author = "Shen, Zibo and Wang, Anzhong and Yin, Shaoyu",
    title = "{Inner radius and energy conditions of dark matter halos surrounding Schwarzschild black holes}",
    eprint = "2408.05417",
    archivePrefix = "arXiv",
    primaryClass = "gr-qc",
    doi = "10.1016/j.physletb.2025.139300",
    journal = "Phys. Lett. B",
    volume = "862",
    pages = "139300",
    year = "2025"
}

@article{Maeda:2024tsg,
    author = "Maeda, Kei-ichi and Cardoso, Vitor and Wang, Anzhong",
    title = "{Einstein cluster as central spiky distribution of galactic dark matter}",
    eprint = "2410.04175",
    archivePrefix = "arXiv",
    primaryClass = "gr-qc",
    doi = "10.1103/PhysRevD.111.044060",
    journal = "Phys. Rev. D",
    volume = "111",
    number = "4",
    pages = "044060",
    year = "2025"
}

@article{Macedo:2024qky,
    author = "Macedo, Caio F. B. and Rosa, Jo{\~a}o Lu{\'\i}s and Rubiera-Garcia, Diego",
    title = "{Optical appearance of black holes surrounded by a dark matter halo}",
    eprint = "2402.13047",
    archivePrefix = "arXiv",
    primaryClass = "gr-qc",
    doi = "10.1088/1475-7516/2024/07/046",
    journal = "JCAP",
    volume = "07",
    pages = "046",
    year = "2024"
}

@article{Xavier:2023exm,
    author = "Xavier, S{\'e}rgio V. M. C. B. and Lima, Junior., Haroldo C. D. and Crispino, Lu{\'\i}s C. B.",
    title = "{Shadows of black holes with dark matter halo}",
    eprint = "2303.17666",
    archivePrefix = "arXiv",
    primaryClass = "gr-qc",
    doi = "10.1103/PhysRevD.107.064040",
    journal = "Phys. Rev. D",
    volume = "107",
    number = "6",
    pages = "064040",
    year = "2023"
}

@article{Dai:2023cft,
    author = "Dai, Ning and Gong, Yungui and Zhao, Yang and Jiang, Tong",
    title = "{Extreme mass ratio inspirals in galaxies with dark matter halos}",
    eprint = "2301.05088",
    archivePrefix = "arXiv",
    primaryClass = "gr-qc",
    doi = "10.1103/PhysRevD.110.084080",
    journal = "Phys. Rev. D",
    volume = "110",
    number = "8",
    pages = "084080",
    year = "2024"
}

@article{Konoplya:2021ube,
    author = "Konoplya, R. A.",
    title = "{Black holes in galactic centers: Quasinormal ringing, grey-body factors and Unruh temperature}",
    eprint = "2109.01640",
    archivePrefix = "arXiv",
    primaryClass = "gr-qc",
    doi = "10.1016/j.physletb.2021.136734",
    journal = "Phys. Lett. B",
    volume = "823",
    pages = "136734",
    year = "2021"
}

@article{Ovgun:2025bol,
    author = {{\"O}vg{\"u}n, Ali and Pantig, Reggie C.},
    title = "{Black hole in the Dekel-Zhao dark matter profile}",
    eprint = "2501.12559",
    archivePrefix = "arXiv",
    primaryClass = "gr-qc",
    doi = "10.1016/j.physletb.2025.139398",
    journal = "Phys. Lett. B",
    volume = "864",
    pages = "139398",
    year = "2025"
}

@misc{Myung:2024tkz,
    author = "Myung, Yun Soo",
    title = "{Shadow bound of black holes with dark matter halo}",
    eprint = "2402.03606",
    archivePrefix = "arXiv",
    primaryClass = "gr-qc",
    month = "2",
    year = "2024"
}

@article{Gliorio:2025cbh,
    author = "Gliorio, Sara and Berti, Emanuele and Maselli, Andrea and Speeney, Nicholas",
    title = "{Extreme mass ratio inspirals in dark matter halos: Dynamics and distinguishability of halo models}",
    eprint = "2503.16649",
    archivePrefix = "arXiv",
    primaryClass = "gr-qc",
    doi = "10.1103/dw6c-14pt",
    journal = "Phys. Rev. D",
    volume = "112",
    number = "12",
    pages = "124050",
    year = "2025"
}

@article{Joshi:2011zm,
    author = "Joshi, Pankaj S. and Malafarina, Daniele and Narayan, Ramesh",
    title = "{Equilibrium configurations from gravitational collapse}",
    eprint = "1106.5438",
    archivePrefix = "arXiv",
    primaryClass = "gr-qc",
    doi = "10.1088/0264-9381/28/23/235018",
    journal = "Class. Quant. Grav.",
    volume = "28",
    pages = "235018",
    year = "2011"
}

\end{document}